\documentclass[twocolumn,trackchanges]{aastex701}

\usepackage[version=4]{mhchem}
\usepackage{booktabs}
\usepackage{multirow}
\usepackage{caption}
\usepackage{rotating}
\usepackage{float}
\usepackage{threeparttable}

\begin{document}

\title{Constraining the Formation Epoch of Interstellar Ices with Gaseous \ce{H2O} and \ce{CH3OH}}

\author[0000-0002-3401-5660]{Julia~C. Santos}
\altaffiliation{51 Pegasi b Fellow}
\affiliation{Center for Astrophysics, Harvard \& Smithsonian, 60 Garden St., Cambridge, MA 02138, USA}
\email[show]{julia.santos@cfa.harvard.edu}  

\author[0000-0001-8798-1347]{Karin~I. \"{O}berg}
\affiliation{Center for Astrophysics, Harvard \& Smithsonian, 60 Garden St., Cambridge, MA 02138, USA}
\email[]{koberg@cfa.harvard.edu} 

\author[0000-0003-1805-3920]{Audrey Coutens}
\affiliation{Université de Toulouse, CNES, CNRS, IRAP, Toulouse, France}
\email[]{audrey.coutens@utoulouse.fr} 

\author[0000-0001-6307-4195]{Daniel Harsono}
\affiliation{Institute of Astronomy, Department of Physics, National Tsing Hua University, Hsinchu, Taiwan}
\email[]{dharsono@gapp.nthu.edu.tw} 



\begin{abstract}
Ices drive interstellar chemical complexity and feed volatiles into planet-forming systems. They form in distinct stages during cloud evolution: an early water-dominated layer, followed by a CO-rich layer where the bulk of methanol ice is expected to form after CO freeze-out. Determining in which phase different molecules predominantly form is essential for assessing how volatiles are inherited or altered during star and planet formation. Yet the formation epochs of several key sulfur-bearing species and complex organics remain uncertain. We present a new empirical framework to distinguish early (water-rich) from late (CO-rich) ice formation using hot-core gas-phase abundances as tracers of sublimated ices. The premise is that molecules formed on similar timescales should exhibit tighter abundance correlations across sources. In this pilot study, we use archival ALMA Band 5 observations of 11 embedded low- to intermediate-mass protostars to measure column densities of \ce{SO2}, \ce{OCS}, \ce{t-HCOOH}, and \ce{CH3OCH3}, and quantify the intrinsic dispersion of their ratios relative to \ce{H2O} and \ce{CH3OH}. We find that \ce{SO2}, \ce{OCS}, and \ce{t-HCOOH} display smaller scatter relative to \ce{H2O} than to \ce{CH3OH}, consistent with predominant formation in the water-rich ice layer. In contrast, \ce{CH3OCH3} correlates more tightly with \ce{CH3OH}, suggesting predominant formation in later stages. Ratios normalized to \ce{H2O} broadly agree with cometary abundances, whereas those normalized to \ce{CH3OH} are systematically lower, except for \ce{CH3OCH3}. This supports relatively low chemical reprocessing of \ce{SO2}, \ce{OCS}, and \ce{t-HCOOH} prior to incorporation into icy planetesimals, while \ce{CH3OH} ice---and linked species such as \ce{CH3OCH3}---may vary more between sources and/or undergo partial destruction before planetesimal formation.
\end{abstract}




\section{Introduction}
\label{sec:intro}

The interstellar medium hosts a diverse chemical inventory, ranging from simple diatomics to prebiotic organics (e.g., \citealt{Muller2005, McGuire2022}). As this chemistry evolves through star and planet formation, it both defines key molecular tracers of physical conditions and sets the initial chemical composition available for the formation of planets and planetesimals (e.g., \citealt{Evans1999, Oberg2021}). Central to this process are interstellar ices: molecules frozen onto dust grains that undergo a rich chemistry and contribute to the primary reservoirs of volatiles ultimately delivered to forming planetary bodies, thereby seeding the chemical conditions for habitability (e.g., \citealt{Oberg2021, Bizzarro2025, vanthoff2026}).

Multiple lines of evidence indicate that interstellar ices exist in an overall stratified structure (e.g., \citealt{Oberg2011, Boogert2015, Bergner2024}): a water-rich layer, commonly referred to as polar ice, forms first under relatively low-density conditions ($n\gtrsim10^3$ cm$^{-3}$, $A_V>1.5$ mag) as a result of reactions between adsorbed H and O (e.g., \citealt{Tielens1982, Hiraoka1998, Mokrane2009, Ioppolo2010}). At higher densities ($n\gtrsim10^4$ cm$^{-3}$, $A_V>3$ mag), gaseous carbon monoxide (CO) molecules heavily freeze out on top of the water-rich ice, forming a second coating known as the CO-rich, or apolar, ice layer (e.g., \citealt{Tielens1991, Pontoppidan2006}). As a result, ice molecules can experience markedly different chemical environments depending on their formation timescales. This environment fundamentally shapes both their observational signatures and subsequent evolution: infrared band profiles and intensities vary dramatically with the surrounding species (e.g., \citealt{Boogert2015}), while physicochemical processes such as diffusion, desorption, and viable reaction pathways depend sensitively on local composition (e.g., \citealt{Cuppen2017, Garrod2022, Cuppen2024}). The fate of an ice molecule therefore depends not only on \textit{how} it forms, but critically on \textit{when} it forms.

Constraining the formation timescales of molecules remains a key challenge. This includes sulfur-containing species with a proposed ice origin. Despite sulfur being one of the most abundant elements in space (S/H $\sim 1.35 \times 10^{-5}$; \citealt{Asplund2009}) and a key biogenic element \citep{Cockell2016}, its chemistry in interstellar environments remains poorly understood. Not only is the bulk of sulfur-containing material in dense cloud regions largely observationally missing---the longstanding ``missing sulfur problem'' (e.g., \citealt{Tieftrunk1994, Wakelam2004, LeGal2021})---but even for the volatile sulfur species that are observationally established, their formation epochs remain unresolved. This is exemplified by sulfur dioxide (\ce{SO2}) and carbonyl sulfide (\ce{OCS}), two of the main sulfur-bearing molecules detected in the gas-phase in star-forming regions (e.g., \citealt{Herpin2009, Drozdovskaya2018, Fontani2023, Keyte2024}) and among the very few sulfur-containing species confirmed or tentatively identified in interstellar ices to date \citep{Palumbo1995, Boogert1997, Boogert2015, Boogert2022, Rocha2024, Gross2026}.

Gas-phase abundances of both \ce{SO2} and \ce{OCS} in diffuse and dense clouds are several orders of magnitude lower than their observed ice abundances (see, e.g., Section 5 in \citealt{Boogert2022} and Section 4.2 in \citealt{Santos2024_ALMAGAL}). This disparity indicates that direct adsorption from the gas phase cannot account for the measured ice column densities, and instead points to formation occurring predominantly through solid-state reactions. Laboratory and theoretical studies generally favor formation via ice reactions involving volatile O and S, which are expected to be most efficient during the low-density stages concurrent with \ce{H2O}-rich ice growth, before most oxygen and sulfur become incorporated into more stable species (e.g., \citealt{Charnley1992, Blitz2000, Garrod2007, Ceccarelli2014, Ferrante2008, Chen2015, Laas2019, Oberg2021, Santos2024_OCS}). In contrast, the observed \ce{OCS} and \ce{SO2} ice band profiles at 4.90 and 7.48 $\mu$m, respectively, are often better reproduced by absorption features in methanol-rich (\ce{CH3OH}) environments rather than \ce{H2O}-dominated matrices (e.g., \citealt{Boogert2022, Rocha2024, Slavicinska2025_OCS}). Because methanol forms predominantly through the hydrogenation of \ce{CO} ice (e.g., \citealt{Tielens1982, Watanabe2002, Santos2022}), it implies higher-density conditions following the catastrophic freeze-out of CO at $A_V>9$ mag \citep{Boogert2015}. These apparent contradictions may arise from methodological limitations: ice band fitting can be degenerate with respect to ice composition, while laboratory and theoretical studies may neglect key chemical pathways. Adjudicating between these conflicting lines of evidence is therefore essential to elucidate the fate of sulfur during star and planet formation.

Similar questions can be asked about the formation timescales of complex organic molecules (COMs; conventionally defined as organic species with $\geq$6 atoms; \citealt{Herbst2009}), which bridge simple interstellar molecules and the more complex prebiotic compounds found in comets, asteroids, and meteorites (e.g., \citealt{Altwegg2017_organics, Furukawa2019, Naraoka2023, Glavin2025}). COMs are generally thought to form in ices during later stages of cloud collapse or within protostellar envelopes, often linked to \ce{CH3OH}, although formation in \ce{H2O}-rich ices has also been proposed (e.g., \citealt{Herbst2009, Oberg2016, Cuppen2024}). Two representative species considered here are dimethyl ether (\ce{CH3OCH3}) and formic acid (\ce{HCOOH}). Although the latter does not strictly meet the (arbitrary) six-atom criterion, it is nonetheless chemically complex by interstellar standards and plays an important role in interstellar organic chemistry. Formic acid has been detected in the gas phase from molecular clouds to protoplanetary disks (e.g., \citealt{Zuckerman1971, Bottinelli2007, Taquet2017, Favre2018}) and has long been proposed as a carrier of the 7.24~$\mu$m ice absorption feature \citep{Schutte1999, Boogert2015}, with recent JWST observations reporting its identification via its 5.8 and 8.2~$\mu$m bands \citep{Rocha2024, Chen2024}. Astrochemical models generally predict that \ce{HCOOH} is mainly formed through solid-state chemistry, with gas-phase formation routes playing a minor role (e.g., \citealt{Garrod2022}). Laboratory and modeling studies identify both polar and apolar ice phases as viable formation sites (e.g., \citealt{Hudson1999, Oberg2009, Ioppolo2011_HCOOH, Qasim2019}), leaving its dominant formation timescale and subsequent chemical evolution uncertain.

Similarly, dimethyl ether is one of the most abundant COMs detected in the gas phase toward inner protostellar envelopes and is the largest molecule identified in protoplanetary disks to date (e.g., \citealt{Brunken2022, Chen2023, Chen2025}). Laboratory experiments and chemical models generally link its formation closely to \ce{CH3OH}, through a combination of cold solid-state chemistry and subsequently warm gas-phase reactions initiated by the sublimation of ice mantles during the protostellar stage (e.g., \citealt{Taquet2016, Garrod2022}). However, its high observed gas-phase abundances in inner protostellar envelopes remain difficult to reproduce with chemical models \citep{Chen2025}. Some proposed pathways to boost \ce{CH3OCH3} production invoke \ce{CH3} radicals (see the discussion in \citealt{Chen2025}), which are expected to be most abundant in polar ice phases where \ce{CH4} forms concomitantly with \ce{H2O} \citep{Boogert2015}. The ice phase in which the bulk of \ce{CH3OCH3} forms therefore remains under debate.

In this paper, we introduce an empirical framework to investigate the formation epoch of ice molecules. This approach is based on observations of gas-phase emission in the warm inner regions of protostellar envelopes, where ices are fully sublimated---commonly referred to as hot cores---and on comparing molecular abundances relative to two reference species: \ce{H2O} and \ce{CH3OH}. The underlying premise is that ice molecules whose bulk abundances are established over similar evolutionary timescales experience comparable physical and chemical conditions prior to sublimation, leading to relatively narrower abundance distributions across sources than species formed at different epochs. The physical origin of such correlations need not be unique, and may reflect a range of underlying connections between molecular abundances that include similar formation pathways, common distant precursors, and comparable chemical and physical processing histories. By benchmarking against these two reference ices, we explore whether this diagnostic can provide insight into the dominant formation epochs of representative sulfur-bearing species and organics: \ce{SO2}, \ce{OCS}, \ce{HCOOH}, and \ce{CH3OCH3}.

\section{Observations and methods} 
\label{sec:obs}

\subsection{The data}
\label{subsec:obs_data}

This work makes use of archival data from the Atacama Large Millimeter/submillimeter Array (ALMA) toward embedded low- to intermediate-mass protostars observed as part of the following programs: 2017.1.00568.S (PI: L. Kristensen), 2017.1.00693.S (PI: J. J\o rgensen), 2019.1.00171.S (PI: M. van ’t Hoff), 2021.1.00319.S (PI: D. Harsono), and 2023.1.01393.S (PI: A. Coutens). All datasets were obtained from the ALMA archive as standard pipeline products publicly available prior to February 2026. Imaging was performed using the CASA software package \citep{CASA2022} with multi-frequency synthesis, Briggs weighting (robust = 0.5), and primary beam correction applied. The CASA and pipeline versions used for calibration and imaging are listed in Appendix~\ref{ap:obs}. With the exception of program 2023.1.01393.S, for which the ALMA calibration pipeline included self-calibration, and the re-imaged B335 data (Section \ref{subsec:mol_dets}), no additional self-calibration was applied to any dataset. From these five programs, we selected sources for which the H$_2$$^{18}$O $3_{1,3}-2_{2,0}$ transition is detected at $>3\sigma$ level. The resulting sample consists of 11 protostars that probe a broad range of physical and chemical conditions. It includes both isolated and clustered sources located in the Serpens, Perseus, Orion, and Ophiuchus molecular clouds, as well as in Bok globules. The sources span bolometric luminosities of $\sim$0.7–110~L$_\odot$ and are situated at distances of $\sim$100–440~pc. A summary of the source properties and their observational parameters is provided in Table \ref{tab:source_params}.

\begin{sidewaystable*}[htb!]
\centering
\caption{Observational parameters and physical properties of the sources}
\begin{tabular}{lcccccccccccc}
\hline
Source$^{a}$    & R.A.$^{b}$ (J2000)& Dec.$^{b}$ (J2000)& Beam      & MRS $^{c}$ & $d$     & $V_{\rm LSR}$ & $L_\mathrm{bol}$  & $T_\mathrm{bol}$   & Class & Ref.  & ALMA Program \\
                & (hh:mm:ss.s)      & (dd:mm:ss.s)      & (\arcsec) & (\arcsec)  & (pc)    & (km s$^{-1}$) & (L$_\odot$)       & (T$_\odot$)        &       &       & \\
\hline
B335            & 19:37:00.90 & +07:34:09.47 & $0.79\times0.51$ & 9.3 & 100 & 8.3  & 0.72       & 45  & 0   & 1--4        & 2017.1.00693.S \\
BHR71-IRS1      & 12:01:36.48 & -65:08:49.30 & $0.75\times0.56$ & 8.6 & 200 & -4.5 & 15         & 51  & 0   & 4--7        & 2017.1.00693.S \\
L483            & 18:17:29.94 & -04:39:39.60 & $0.86\times0.54$ & 8.3 & 200 & 5.5  & 10         & 49  & 0   & 4, 8--10    & 2017.1.00693.S \\
B1-c            & 03:33:17.89 & +31:09:31.71 & $0.87\times0.53$ & 9.0 & 320 & 6.4  & 5.9$^{d}$  & 56  & 0   & 4, 11--13   & 2019.1.00171.S \\
SerpS-MM18a     & 18:30:04.12 & -02:03:02.62 & $0.38\times0.34$ & 5.4 & 436 & 8.1  & 20$^{e}$   & --  & 0   & 14--16      & 2023.1.01393.S \\
Serp-SMM1a      & 18:29:49.80 & +01:15:20.33 & $0.38\times0.35$ & 5.6 & 436 & 8.5  & 109        & --  & 0   & 14,17,18    & 2023.1.01393.S \\
Ser-emb11W      & 18:29:06.62 & +00:30:33.91 & $0.38\times0.35$ & 5.5 & 436 & 8.5  & 5.3$^{f}$  & 77  & 0/I & 14,19,20    & 2023.1.01393.S \\
HOPS108         & 05:35:27.08 & -05:10:00.07 & $0.40\times0.33$ & 5.4 & 420 & 12.3 & 7.0$^{g}$  & 38  & 0   & 21--26      & 2023.1.01393.S \\
HOPS373         & 05:46:30.90 & -00:02:35.22 & $0.40\times0.34$ & 5.6 & 420 & 10.3 & 5.32       & 37  & 0   & 21,22,26,27 & 2023.1.01393.S \\
IRAS16293-2422B & 16:32:22.58 & -24:28:32.80 & $0.37\times0.30$ & 5.2 & 120 & 2.7  & 3.0        & --  & 0   & 28--30      & 2017.1.00568.S \\
IRAS2A          & 03:28:55.57 & +31:14:36.90 & $0.46\times0.19$ & 4.2 & 320 & 7.5  & 68$^{d}$   & 58  & 0   & 31--34      & 2021.1.00319.S \\
\hline
\end{tabular}

\begin{minipage}{\textwidth}
\footnotesize
Notes: \\
$^{a}$ Source names follow the conventions from their respective ALMA programs.\\
$^{b}$ The coordinates correspond to the pixel from which the spectra were extracted.\\
$^{c}$ Maximum recoverable scale.\\
$^{d}$ Luminosity from Ref.~18 corrected for $d=320$ pc.\\
$^{e}$ Internal luminosity. \\
$^{f}$ Luminosity from Ref.~20 corrected for $d\sim300$ pc \citep{vantHoff2024}; value corresponds to both binary components combined. \\
$^{g}$ Earlier estimate of 37~L$_\odot$ \citep{Furlan2014}.

\medskip
References: \\
1 \cite{Olofsson2009}; 
2 \cite{Cabedo2021}; 
3 \cite{Evans2015}; 
4 \cite{Yang2018}; 
5 \cite{Straizys1994}; 
6 \cite{Bourke1997}; 
7 \cite{Tobin2019_VANDAM}; 
8 \cite{Jacobsen2019}; 
9 \cite{Hirota2009}; 
10 \cite{Tafalla2000}; 
11 \cite{Ortiz-Leon2018}; 
12 \cite{Stephens2019}; 
13 \cite{Tobin2016}; 
14 \cite{Ortiz-Leon2017};
15 \cite{Podio2021};
16 \cite{Ortiz-Leon2021};
17 \cite{Lee2014};
18 \cite{Karska2018}; 
19 \cite{Martin-Domenech2021};
20 \cite{Enoch2009}; 
21 \cite{Menten2007};
22 \cite{Kim2008};
23 \cite{Kounkel2017};
24 \cite{Chahine2022}
25 \cite{Osorio2017};
26 \cite{Furlan2016};
27 \cite{Kang2015};
28 \cite{Loinard2008};
29 \cite{Jorgensen2011}
30 \cite{Jakobsen2018}; 
31 \cite{Cernis1990};
32 \cite{Imai2018};
33 \cite{Jorgensen2004};
34 \cite{Hatchell2007}.
\end{minipage}

\label{tab:source_params}
\end{sidewaystable*}

The data used in this work were obtained with ALMA Band 5. The observations have angular resolutions ranging from $\sim0.3-0.7$\arcsec, corresponding to physical scales of $\sim$40–220 au at the distances of the sources. The spectral resolution varies between 0.2 and 1.5 km~s$^{-1}$ depending on the spectral window, and in all cases is sufficient to spectrally resolve the targeted molecular lines. For IRAS 16293–2422B (hereafter IRAS 16293B), the spectra were extracted from the offset position at $\sim$60 au from the source, which minimizes absorption against the strong dust continuum while preserving strong line emission. This extraction position matches that adopted in many studies from the Protostellar Interferometric Line Survey (PILS; see, e.g., \citealt{Countens2016, Lykke2017, Jorgensen2018, Drozdovskaya2018}). For all other sources, the spectra were extracted at the continuum peak positions. 

\subsection{Line analysis}
\label{subsec:obs_analy}

The molecules targeted in this study include the two benchmark species tracing early (polar) versus late (apolar) ice-matrix formation, \ce{H2O} and \ce{CH3OH}, as well as four key molecules whose formation epochs remain unconstrained between early and late stages: \ce{SO2}, \ce{OCS}, \ce{HCOOH}, and \ce{CH3OCH3}. For water, the minor isotopologue H$_2$$^{18}$O is required because the main isotopologue is affected by telluric contamination, extended emission, optical depth effects, and maser emission. As part of the selection criteria, all sources show detections of the H$_2$$^{18}$O $3_{1,3}-2_{2,0}$ transition at $>3\sigma$ level. For the remaining molecules, different isotopologues are covered across the various ALMA programs analyzed here, so the specific ones used to derive column densities for the main species are summarized in Table~\ref{tab:isotops}.

\begin{table*}[htb!]
\centering
\caption{Isotopologues from which column densities were derived for each source.}
\begin{tabular}{lcccccc}
\hline
Source          &   \ce{H2O}        &   \ce{CH3OH}                     &   \ce{SO2}        &   \ce{OCS}         &   \ce{t-HCOOH}    &   \ce{CH3OCH3}\\        
\hline
B335            &   H$_2$$^{18}$O   &   \ce{^{13}CH3OH}                &   \ce{SO2}        &   \ce{OC^{34}S}    &   \ce{t-HCOOH}    &   \ce{CH3OCH3}\\   
BHR71-IRS1      &   H$_2$$^{18}$O   &   \ce{^{13}CH3OH}                &   \ce{SO2}        &   \ce{OC^{34}S}    &   \ce{t-HCOOH}    &   \ce{CH3OCH3}\\   
L483            &   H$_2$$^{18}$O   &   Ref. [1] $^{a}$                 &  \ce{SO2}        &   \ce{OC^{34}S}    &   \ce{t-HCOOH}    &   \ce{CH3OCH3}\\   
B1-c            &   H$_2$$^{18}$O   &   \ce{^{13}CH3OH}                &   \ce{SO2}        &   \ce{OCS}         &   \ce{t-HCOOH}    &   \ce{CH3OCH3}\\        
SerpS-MM18a     &   H$_2$$^{18}$O   &   CH$_3$$^{18}$OH, \ce{CH3OH}    &   \ce{SO2}        &   \ce{O^{13}CS}    &   \ce{t-HCOOH}    &   \ce{CH3OCH3}\\   
Serp-SMM1a      &   H$_2$$^{18}$O   &   CH$_3$$^{18}$OH, \ce{CH3OH}    &   \ce{^{34}SO2}   &   \ce{O^{13}CS}    &   \ce{t-HCOOH}    &   \ce{CH3OCH3}\\   
Ser-emb11W      &   H$_2$$^{18}$O   &   CH$_3$$^{18}$OH, \ce{CH3OH}    &   \ce{SO2}        &   \ce{O^{13}CS}    &   \ce{t-HCOOH}    &   \ce{CH3OCH3}\\   
HOPS108         &   H$_2$$^{18}$O   &   CH$_3$$^{18}$OH, \ce{CH3OH}    &   \ce{SO2}&   \ce{O^{13}CS}    &   \ce{t-HCOOH}    &   \ce{CH3OCH3}\\   
HOPS373         &   H$_2$$^{18}$O   &   CH$_3$$^{18}$OH, \ce{CH3OH}    &   \ce{^{34}SO2}   &   \ce{O^{13}CS}    &   \ce{t-HCOOH}    &   \ce{CH3OCH3}\\  
IRAS16293-2422B &   H$_2$$^{18}$O   &   Ref. [2]                       &   Ref. [3]        &   Ref. [3]         &   Ref. [2]        &   Ref. [2]\\              
IRAS2A          &   H$_2$$^{18}$O   &   \ce{^{13}CH3OH}                &   \ce{SO2}        &   \ce{O^{13}CS}         &   \ce{t-HCOOH}    &   \ce{CH3OCH3}\\ 
\hline
\end{tabular}
\begin{minipage}{\textwidth}
\footnotesize
Notes: \\
$^{a}$ Corrected for beam-dilution assumptions.\\
References: \\
1. \cite{Jacobsen2019}; 2. \cite{Jorgensen2018}; 3. \cite{Drozdovskaya2018}.\\
\end{minipage}
\label{tab:isotops}
\end{table*}

Similarly to \ce{H2O}, the main isotopologue of \ce{CH3OH} is usually optically thick, and therefore minor isotopologues are needed to derive reliable column densities. The observations of the five sources in program 2023.1.01393.S only cover weak ($A_{\rm ij}<10^{-7}$ s$^{-1}$ and/or $E_{\rm up}>360$ K) transitions of either \ce{^{13}CH3OH} or CH$_3$$^{18}$OH, none of which are detected above the 3$\sigma$ threshold. For these sources, non-detections are converted into upper limits on \ce{CH3OH} column densities, which are combined with lower limits derived from the main isotopologue assuming optically thin emission. For L483, the only detected \ce{^{13}CH3OH} line is likely affected by continuum-level uncertainties in the extracted spectrum, and potentially self-absorption. We thus consider it unreliable and adopt the values from \cite{Jacobsen2019}, adjusted for our beam-dilution assumptions. In the case of IRAS 16293B, among the targeted molecules, only transitions of H$_2$$^{18}$O are reliably covered; the remaining species are either not covered or are substantially affected by optical-depth effects. We therefore adopt the \ce{CH3OH}, \ce{SO2}, \ce{OCS}, \ce{t-HCOOH}, and \ce{CH3OCH3} column densities reported by the PILS survey for the same extraction position and assuming a source size of 0.5\arcsec\ \citep{Jorgensen2018, Drozdovskaya2018}, and derive here only the H$_2$$^{18}$O column density for IRAS 16293B. For all remaining sources, formic acid is observed in its most stable and abundant \textit{trans} conformer (\ce{t-HCOOH}). Its column density, as well as that of \ce{CH3OCH3}, are derived from the major isotopologue lines in all cases. A summary of the main transitions covered in each dataset is provided in Appendix \ref{ap:obs}, Table \ref{tab:transitions_part1}.

Column densities are derived by fitting the spectra of each source using the CASSIS spectral analysis tool\footnote{https://cassis.irap.omp.eu/} \citep{Vastel2015} under the assumption of local thermodynamic equilibrium (LTE). Potential contamination from blended transitions of abundant species typically observed in hot cores is systematically assessed and incorporated into the spectral modeling. When line intensities do not reach the 3$\sigma$ threshold, upper limits are reported based on the integrated line intensities. The spectroscopic parameters used in the fits are taken from the Cologne Database for Molecular Spectroscopy (CDMS; \citealt{Muller2001, Muller2005}) and the Jet Propulsion Laboratory (JPL) catalog \citep{pic1998}.

All observed lines are fitted interactively, adopting increments of 0.1 km s$^{-1}$ for $V_{\rm LSR}$ and FWHM, and 0.1 dex in column density, following the methodology described in \cite{Nazari2021}. Best-fitting models are determined by visual inspection. As many species are detected in only a single transition or in transitions with similar upper-level energies, their excitation temperatures are largely unconstrained. To ensure consistency with previous studies based on the same datasets \citep{Jensen2019, vantHoff2022}, we therefore fix the excitation temperature to $T_{\rm ex} = 124$ K for all molecules in all sources. Varying $T_{\rm ex}$ between 100 and 250 K changes the derived column density ratios typically by less than a factor of $\sim$1.6, without significantly affecting the relative abundance distributions that are the primary focus of this work. For more elaboration see Appendix \ref{ap:fixed_Tex_area_corr}. Furthermore, we assessed the attenuation of continuum emission behind the line-emitting gas by including the measured local continuum brightness in the background term. For nine of the eleven sources, this changes the derived column densities by less than 10\%, so we retained the cosmic microwave background-only treatment. For Serp-SMM1a and IRAS2A, however, the continuum brightness temperatures are $\sim68$ and $\sim25$ K, respectively, and we therefore included the local continuum explicitly in the LTE fits. This increases their fitted column densities by 113\% and 20\%, respectively.

To estimate the uncertainties in the FWHM and column densities ($N$), we performed an additional grid-based fitting procedure. In this approach, $N$ and FWHM are varied over a predefined grid, while the source velocity is fixed to the best-fit value obtained from the manual fitting. The optimal model is identified as the grid point that minimizes the reduced $\chi^2$ value, and in all but the most heavily blended cases is equivalent to the manual best fit. Where the two disagree, we give preference to the manual fit, as the grid-based approach is less reliable for blended transitions. In this work, $N$ is varied from $1 \times 10^{13}$ to $1 \times 10^{18}$ cm$^{-2}$ in steps of 0.1 dex, while the FWHM is varied from 0.5 to 8 km s$^{-1}$ in increments of 0.1 km s$^{-1}$. The uncertainties on $N$ and FWHM are the ranges of values spanned by all grid points within the $2\sigma$ confidence region. A typical $10\%$ flux calibration uncertainty is added in quadrature to the fit uncertainties, resulting in $2\sigma$ uncertainties on $N$ of 20--25\%. For IRAS16293B, we adopt the uncertainties in $N$ reported by \cite{Drozdovskaya2018} and \cite{Jorgensen2018}.

Extended emission may contribute to some of the lines analyzed here, particularly in sources where \ce{SO2} is probed by its main isotopologue---a known outflow tracer \citep{Codella2014, Taquet2020}. However, the narrow ($\sim3-5$ km~s$^{-1}$) \ce{SO2} line profiles indicate a limited contribution from outflows, which is corroborated by the overall compact morphology observed in its integrated intensity maps (Appendix \ref{ap:mom0s}). Furthermore, any extended emission affecting \ce{SO2} is unlikely to bias differently the abundance ratios with respect to \ce{H2O} versus \ce{CH3OH}, since both denominators trace compact emission. In other words, any potential extended emission would affect both benchmarking comparisons similarly, and therefore would not affect the overall conclusions.

Optical depth effects may also impact the derived column densities of all main isotopologues detected in this work, as well as \ce{^{13}CH3OH}. We assess this possibility by comparing the continuum-subtracted peak line brightness temperatures with the assumed excitation temperature and deriving the optical depth $\tau$ under two geometric assumptions: (i) a source size set by the binding energy of each species, and (ii) set by the \ce{H2O} sublimation front (see Appendix~\ref{ap:line_tau} for details). We find that the column densities can generally be treated as optically thin for nearly all cases even in the most compact scenario. The exceptions are \ce{SO2} in B335, \ce{OCS} in B1-c, and \ce{CH3OCH3} in Ser-emb11W, for which $\tau \sim 0.4$–$1.5$ when assuming emission confined to the \ce{H2O} sublimation front. For these cases, we apply the corresponding opacity correction factors $C_\tau = \tau / (1 - e^{-\tau})$. If instead optically thin emission is assumed for all species, the qualitative trends and conclusions of this work remain unchanged. However, uncertainties in the adopted emitting sizes and excitation temperatures propagate into the inferred optical depths; in particular, emitting radii smaller than those assumed here---which may arise from disks or other structures not accounted for in our emitting size estimations---would imply larger optical depths and opacity corrections. A dedicated observational campaign targeting minor isotopologues in selected transitions would be valuable to better constrain such effects.

As the source sizes are not known a priori, we initially assume that the emission fully fills the beam (i.e., a beam dilution factor of unity) when deriving column densities. The exception is IRAS 16293B, for which a source size of 0.5\arcsec \ is adopted in accordance with the PILS survey. Column densities derived from minor isotopologues are converted to those of the main isotopologue using standard isotopic ratios representative of the solar neighborhood (\ce{^{16}O}/\ce{^{18}O} = 560, \ce{^{12}C}/\ce{^{13}C} = 66, \ce{^{32}S}/\ce{^{34}S} = 24; \citealt{Yan2023}).
\section{Results} 
\label{sec:results}

\subsection{Molecule detections}
\label{subsec:mol_dets}

\begin{figure*}[htb!]
    \centering
    \includegraphics[width=0.9\linewidth]{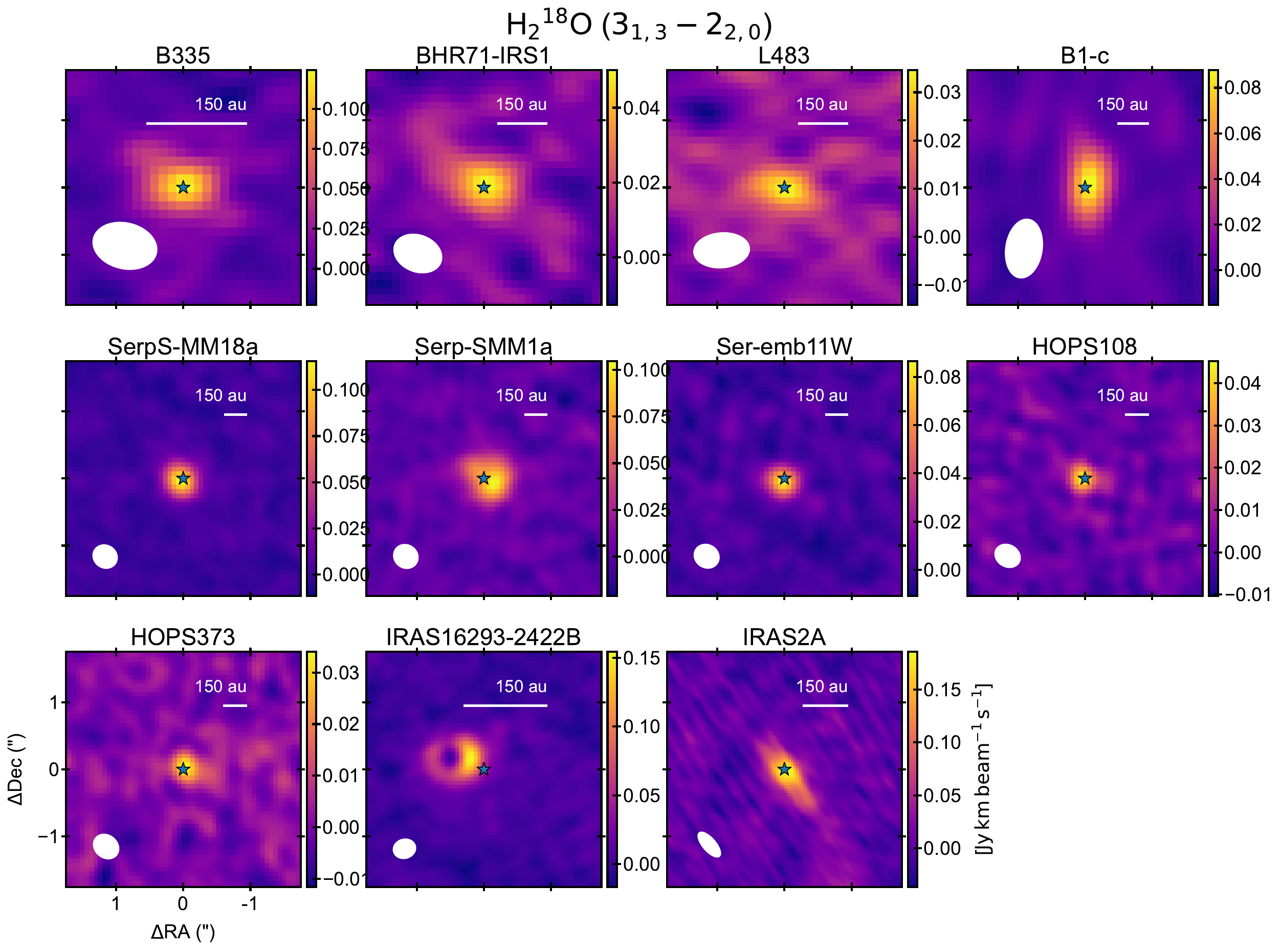}
    \caption{Integrated intensity maps of the H$_2$$^{18}$O $3_{1,3}-2_{2,0}$ ($E_{\rm up} = 203.7$ K, $A_{\rm ij} = 4.8\times10^{-6}$ s$^{-1}$) line toward the 11 sources explored in this work. The integration limits are set to [-2, 2] km s$^{-1}$ with respect to the sources’ $V_{\mathrm{LSR}}$. The star denotes the pixel position from which the spectra were extracted, corresponding to the peak continuum intensity except for IRAS16293B (see text). The beam size is shown in the lower-left corner of each panel, and a scale bar corresponding to 150 au at the source distance is depicted in the upper-right corner.}
    \label{fig:mom0_H218O}
\end{figure*}

\begin{figure*}[htb!]
    \centering
    \includegraphics[width=\linewidth]{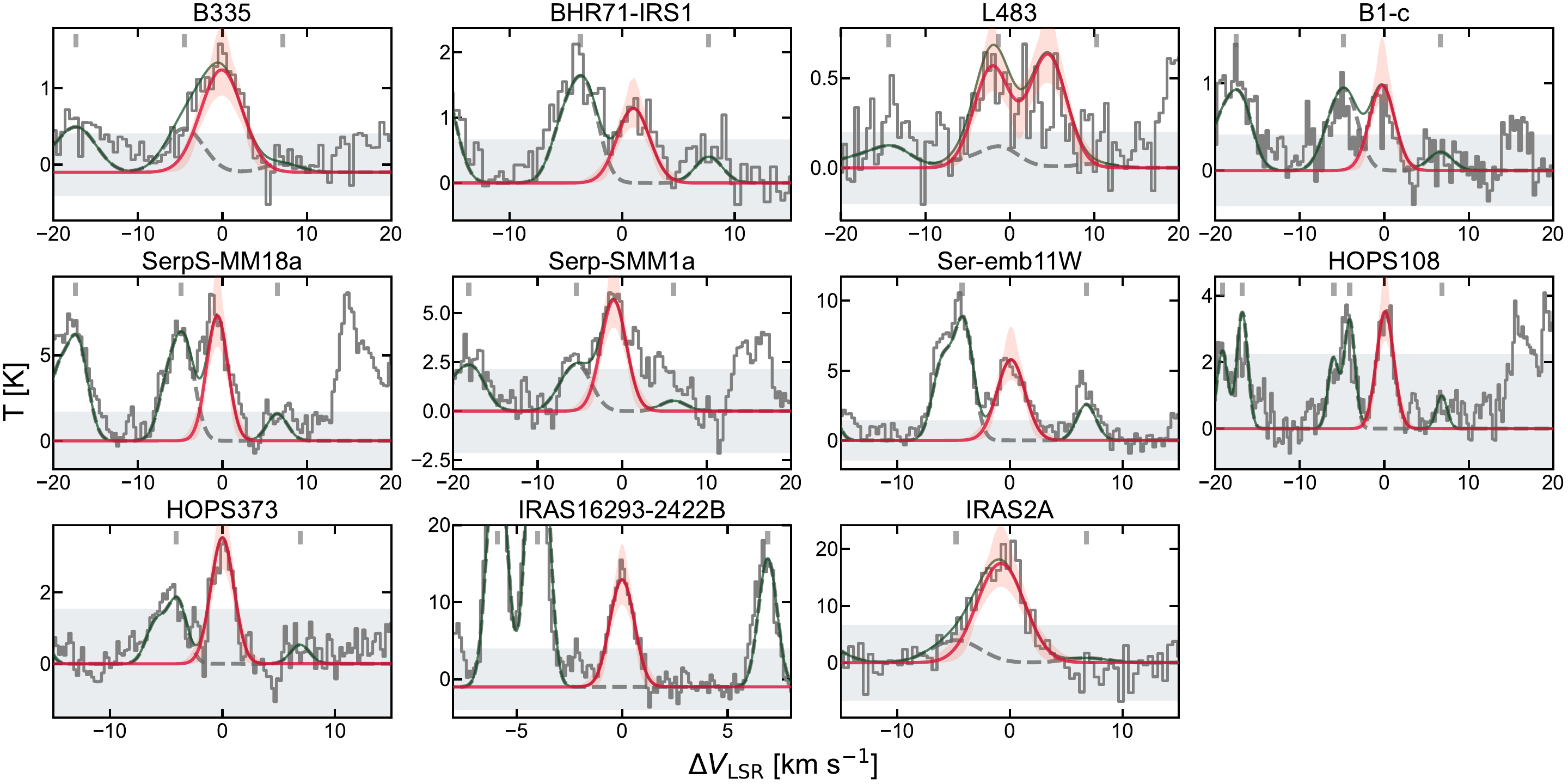}
    \caption{Observed spectra centered on the H$_2$$^{18}$O $3_{1,3}-2_{2,0}$ line, superimposed by their best-fit models (red). The \ce{CH3OCH3} contribution is shown in dashed gray and the full model in solid dark green. Gray rectangles mark \ce{CH3OCH3} transitions. The red shaded region indicates the 2$\sigma$ fit uncertainty while the gray shaded region delimits the 3$\sigma$ detection threshold.}
    \label{fig:dets_H218O}
\end{figure*}

Figure \ref{fig:mom0_H218O} presents the integrated intensity maps of the H$_2$$^{18}$O $3_{1,3}-2_{2,0}$ transitions toward the 11 sources explored in this work. To the best of our knowledge, this constitutes the largest compilation to date of H$_2$$^{18}$O detections toward low- and intermediate-mass young stellar objects, nearly tripling the previously available ALMA sample of four protostars. The extracted spectra centered on the same transition are shown in Figure \ref{fig:dets_H218O}, together with the best-fit LTE models. For clarity, spectra with more than 10 resolution elements per line FWHM were rebinned to that limit (see Appendix \ref{ap:line_fits} for the fitted FWHMs). Spectral windows that already had poorer resolution than that were not rebinned. 

From Figure \ref{fig:mom0_H218O}, the emission is generally compact and centrally peaked, with characteristic sizes comparable to the synthesized beam. This is consistent with an origin in the hot core region where water ice has fully sublimated. Likewise, all molecules analyzed in this work exhibit predominantly compact morphologies, with marginal to no evidence of extended emission. To illustrate this, integrated intensity maps of \ce{SO2} are shown in Appendix \ref{ap:mom0s}.

The detections in Figure \ref{fig:dets_H218O} span $\sim5$–$13\sigma$ and, in all cases, have line peak velocities that agree with previously reported source systemic velocities to within $\lesssim 0.8$ km s$^{-1}$. The best-fit parameters ($N$, FWHM, $V_{\mathrm{LSR}}$) are listed in Appendix \ref{ap:line_fits}, Table \ref{tab:fit_params}. These account for nearby \ce{CH3OCH3} transitions that can partially blend with the water line (see the dashed lines in Fig. \ref{fig:dets_H218O}). In any case, including \ce{CH3OCH3} in the fit has a minimal ($\lesssim 8\%$) effect in the derived $N$(H$_2$$^{18}$O). L483 exhibits two distinct velocity components, consistent with previous studies of this source based on the same dataset \citep{Jensen2019}, and our derived $V_{\mathrm{LSR}}$ and FWHM values for both components are in good agreement with their results. 

For the sources with previously reported H$_2$$^{18}$O column densities derived from the same datasets (L483, BHR71-IRS1, B335, and B1-c; \citealt{Jensen2019, vantHoff2022}), we find good agreement for L483 and BHR71-IRS1. For B335, the archival data initially yielded $N$(H$_2^{18}$O) about three times higher than reported by \citet{Jensen2019}, who used a dedicated H$_2^{18}$O SPW with finer spectral resolution. As no pipeline-processed cube of this SPW is available in the ALMA archive, we re-imaged it from the archived visibilities with the NRAO re-imaging service\footnote{https://data.nrao.edu}, using the current ALMA pipeline (2025.1.0.36) with self-calibration, and derive $N$(H$_2^{18}$O) and $N$(\ce{SO2}) for B335 from these data. These images are available in the NRAO archive under project code 2017.1.00693.S. The resulting $N$(H$_2^{18}$O) $= (5.0\pm1.0)\times10^{15}$ cm$^{-2}$ is closer to the value of \citet{Jensen2019}, but still a factor of $\sim$1.7 higher, possibly due to the additional self-calibration they applied. The remaining B335 species are derived from the archival coarser SPWs. To place them on the same flux scale, we scale their column densities by $\sim$0.54, the ratio of the integrated intensities (independent of channel width) of the \ce{SO2} and H$_2^{18}$O lines measured in both the re-imaged dedicated SPW and the archival coarser SPW. Re-imaging the same SPW for L483 yields virtually identical column densities than the archival cubes. In general, calibration and imaging differences can alter absolute column densities, but they cancel in abundance ratios as long as all species in a source are derived from consistently processed data, which the scaling ensures for B335. For B1-c, our column density is approximately two orders of magnitude lower than the $(1.3 \pm 0.1) \times 10^{17}$ cm$^{-2}$ reported by \cite{vantHoff2022}, who assumed a compact emitting region with a 40 au diameter. Adopting a similar source size instead of beam-filling emission would bring our result into good (within $30\%$) agreement.

\begin{figure*}[htb!]
    \centering
    \includegraphics[width=\linewidth]{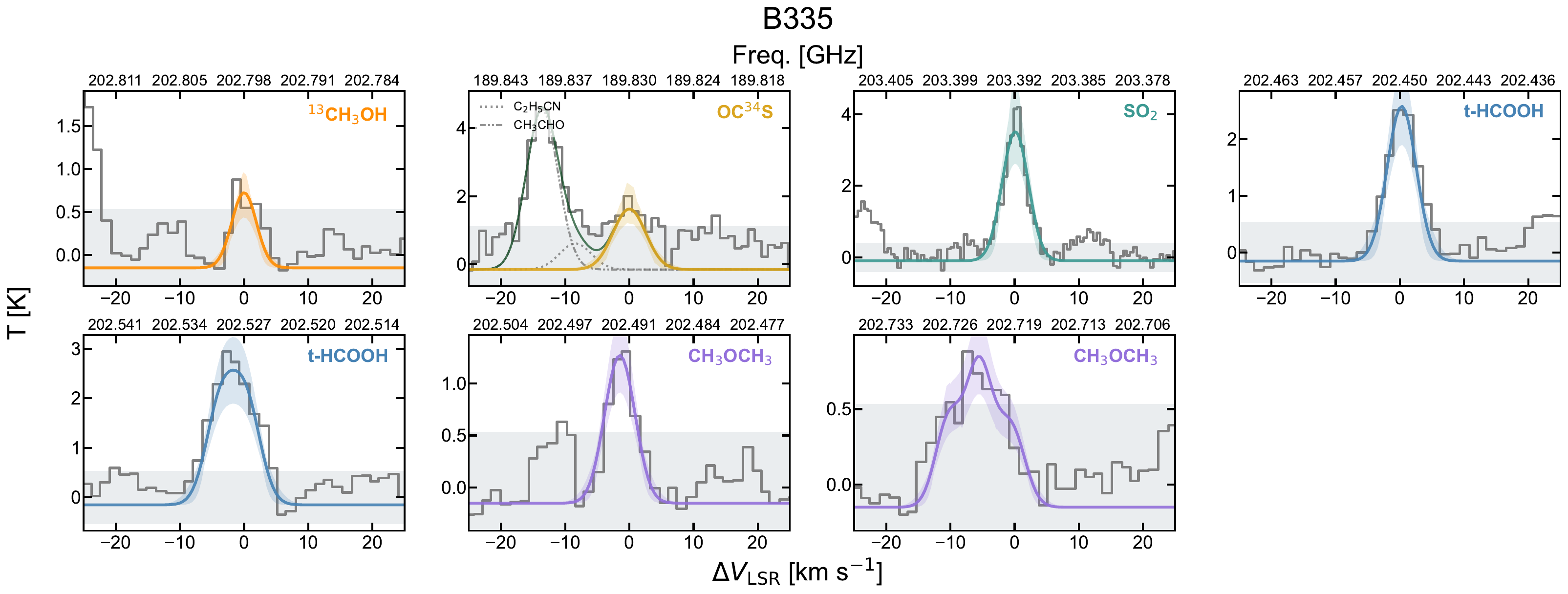}
    \caption{Observed spectrum of B335 centered on the main lines of \ce{CH3OH}, \ce{OCS}, \ce{SO2}, \ce{t-HCOOH}, and \ce{CH3OCH3} used to derive their column densities, superimposed by the best-fit LTE model. Any contribution from blended species is shown in gray and the full model in solid dark green. The shaded region around each model indicates the corresponding $2\sigma$ fit uncertainty, while the gray shaded area marks the $3\sigma$ threshold. The complete figure set (10 images) is available in the online journal.}
    \label{fig:other_dets_B335}
\end{figure*}

In addition to H$_2$$^{18}$O, we target transitions of \ce{CH3OH}, \ce{SO2}, \ce{OCS}, \ce{CH3OCH3}, and \ce{t-HCOOH}, including major and minor isotopologues. An example of these detections and their corresponding best-fit LTE model for B335 is shown in Figure \ref{fig:other_dets_B335}; the spectra for the remaining sources are available in the online journal and, for the review process, are presented in Appendix \ref{ap:line_fits}. As for H$_2$$^{18}$O, spectra with resolution $>10$ channels across the line FWHM were rebinned, and the best-fit parameters are summarized in Table \ref{tab:fit_params}. For each source, the derived FWHM and $V_{\mathrm{LSR}}$ values are consistent across the different molecules. Together with the relatively narrow linewidths and compact integrated intensity maps, this supports an origin from the hot core region. 

\subsection{Column density ratios}
\label{sec:n_ratios}
From the best-fit LTE models to the observations, we derive column density ratios of \ce{SO2}, \ce{OCS}, \ce{CH3OCH3}, and \ce{t-HCOOH} relative to both \ce{H2O} and \ce{CH3OH} (Table \ref{tab:N_ratios}). These values assume that both the numerator and denominator species uniformly fill the beam, which may not be fully accurate. The lines probe compact hot-core emission, so the emitting regions may be smaller than the beam, even at the high angular resolution of these observations, and the beam dilution will depend on the source luminosity and distance. If molecules desorb at their intrinsic sublimation temperatures, their emitting regions may also differ in size within a given source. Conversely, these differences may be reduced if entrapment in water ice is important (e.g., \citealt{Simon2023}). Furthermore, episodic luminosity bursts (e.g., FU Ori-type events) could further complicate the present-day sublimation radii, as the ice recondensation after such events would also be shaped by differential adsorption according to each species' binding energies. To bracket these possibilities, we consider two limiting scenarios: (i) all species share similar emitting areas (as assumed in Table \ref{tab:N_ratios}), and (ii) molecules desorb at their respective sublimation temperatures, requiring molecule- and source-specific beam dilution corrections (Appendix \ref{ap:fixed_Tex_area_corr}). In either cases, the relative trends between species and the comparison between the denominators (\ce{H2O} or \ce{CH3OH}) yield the same qualitative outcomes.

\begin{table*}[htb!]
\centering
\caption{Column density ratios.}
\begin{tabular}{lcccc}
\hline
\multicolumn{5}{c}{X = $N$(\ce{H2O})}\\
Source  & $N$(\ce{SO2})/X ($\times10^{-4}$) & $N$(\ce{OCS})/X ($\times10^{-3}$) & $N$(\ce{t-HCOOH})/X ($\times10^{-4}$) & $N$(\ce{CH3OCH3})/X ($\times10^{-3}$) \\
\hline
B335 & $8.39(2.37)$ & $4.62(1.51)$ & $6.55(2.14)$ & $1.50(0.49)$ \\
BHR71-IRS1 & $6.43(2.35)$ & $8.57(3.14)$ & $2.29(0.84)$ & $3.57(1.31)$ \\
L483 & $9.62(3.52)$ & $<4.40$ & $<1.79$ & $2.79(1.02)$ \\
B1-c & $2.84(1.04)$ & $1.89(0.69)$ & $3.33(1.22)$ & $7.71(2.82)$ \\
SerpS-MM18a & $3.70(1.35)$ & $8.42(3.08)$ & $3.57(1.31)$ & $7.65(2.80)$ \\
Serp-SMM1a & $56.04(20.52)$ & $5.89(2.16)$ & $4.53(1.66)$ & $3.43(1.26)$ \\
Ser-emb11W & $8.12(2.97)$ & $23.57(8.63)$ & $2.44(0.89)$ & $22.02(8.06)$ \\
HOPS108 & $6.49(2.38)$ & $13.50(4.46)$ & $2.05(0.75)$ & $6.49(2.38)$ \\
HOPS373 & $46.75(13.60)$ & $15.64(5.17)$ & $5.19(1.51)$ & $3.25(1.07)$ \\
IRAS16293B $^{a}$ & $5.61(1.28)$ & $14.03(3.21)$ & $34.94(10.02)$ & $15.31(4.39)$ \\
IRAS2A & $6.16(2.25)$ & $6.10(2.23)$ & $6.77(2.48)$ & $1.54(0.56)$ \\

\hline
\multicolumn{5}{c}{X = $N$(\ce{CH3OH})}\\
Source  & $N$(\ce{SO2})/X ($\times10^{-3}$) & $N$(\ce{OCS})/X ($\times10^{-2}$) & $N$(\ce{t-HCOOH})/X ($\times10^{-3}$) & $N$(\ce{CH3OCH3})/X ($\times10^{-2}$) \\
\hline
B335 & $7.77(3.26)$ & $4.28(1.93)$ & $6.06(2.73)$ & $1.39(0.63)$ \\
BHR71-IRS1 & $2.84(1.04)$ & $3.79(1.39)$ & $1.01(0.37)$ & $1.58(0.58)$ \\
L483 $^{b}$ & $2.12(0.78)$ & $<0.97$ & $<0.39$ & $0.62(0.23)$ \\
B1-c & $0.29(0.11)$ & $0.20(0.07)$ & $0.35(0.13)$ & $0.80(0.29)$ \\
SerpS-MM18a & $>0.21$ & $>0.47$ & $>0.20$ & $>0.43$ \\
  & $<1.07$ & $<2.44$ & $<1.04$ & $<2.22$ \\
Serp-SMM1a & $>3.64$ & $>0.38$ & $>0.29$ & $>0.22$ \\
  & $<40.80$ & $<4.29$ & $<3.30$ & $<2.50$ \\
Ser-emb11W & $>0.60$ & $>1.73$ & $>0.18$ & $>1.62$ \\
  & $<2.94$ & $<8.54$ & $<0.88$ & $<7.98$ \\
HOPS108 & $>0.36$ & $>0.74$ & $>0.11$ & $>0.36$ \\
  & $<4.00$ & $<8.32$ & $<1.26$ & $<4.00$ \\
HOPS373 & $>1.51$ & $>0.51$ & $>0.17$ & $>0.11$ \\
  & $<19.20$ & $<6.42$ & $<2.13$ & $<1.33$ \\
IRAS16293B $^{a}$ & $0.88(0.20)$ & $2.20(0.49)$ & $5.48(1.55)$ & $2.40(0.68)$ \\
IRAS2A & $3.37(1.23)$ & $3.33(1.22)$ & $3.70(1.36)$ & $0.84(0.31)$ \\
\hline
\end{tabular}
\begin{minipage}{\textwidth}
\footnotesize
Uncertainties are reported in parenthesis and correspond to 2$\sigma$ confidence intervals derived from the $\Delta\chi^2$ distribution.\\
$^{a}$ Stands for IRAS16293-2422B. $N$(\ce{CH3OH}), $N$(\ce{SO2}), $N$(\ce{OCS}), $N$(\ce{t-HCOOH}), and $N$(\ce{CH3OCH3}) are taken from \cite{Jorgensen2018, Drozdovskaya2018}.\\
$^{b}$ $N$(\ce{CH3OH}) is taken from \cite{Jacobsen2019} and corrected for our beam-dilution assumptions.
\end{minipage}
\label{tab:N_ratios}
\end{table*}

\begin{figure*}[htb!]
    \centering
    \includegraphics[width=\linewidth]{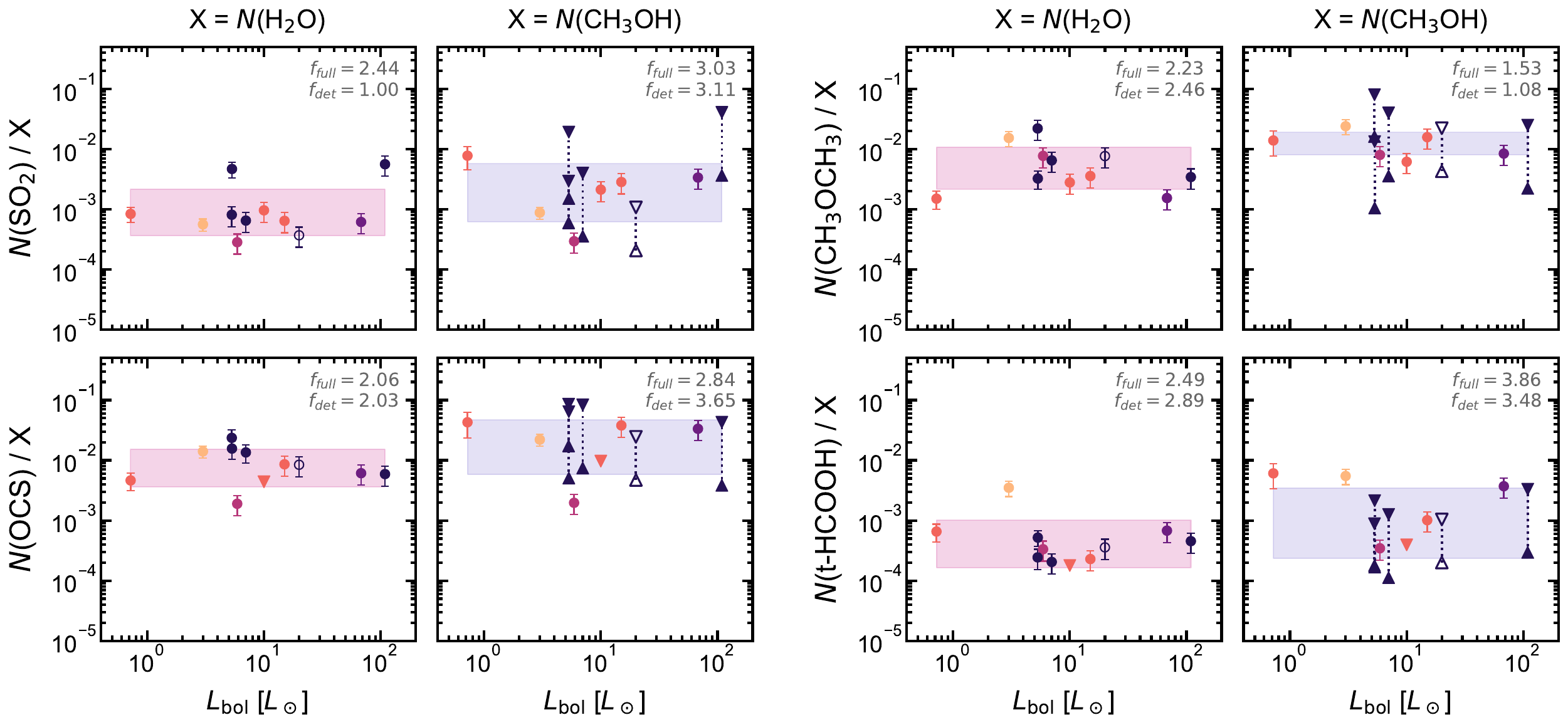}
    \caption{Column density ratios of \ce{SO2}, \ce{OCS}, \ce{CH3OCH3}, and \ce{t-HCOOH} relative to \ce{H2O} or \ce{CH3OH} as a function of source bolometric luminosity. Ratios derived in this work are shown as circular markers, with error bars corresponding to $2\sigma$ uncertainties and colors indicating sources observed within the same ALMA program. Upper and lower limits are represented by downward- and upward-pointing triangles, respectively. The open markers denotes SerpS-MM18a, for which the plotted abscissa value is the internal rather than bolometric luminosity (Table \ref{tab:source_params}). The shaded band indicates the intrinsic scatter inferred from the MCMC posterior of the full sample. The spread factors corresponding to the full sample ($f_\mathrm{full}$, all 11 sources) and to the restricted subset ($f_\mathrm{det}$, in which both \ce{H2O} and \ce{CH3OH} are directly detected) are reported in the upper-right corner.}
    \label{fig:N_N_L}
\end{figure*}

Figure \ref{fig:N_N_L} shows the column density ratios as a function of source luminosity. We note that SerpS-MM18a is plotted using its internal luminosity, as no bolometric value is currently publicly available to the best of our knowledge. Its true bolometric luminosity may therefore be somewhat higher, though this does not alter the general trend. Overall, no clear correlation is observed between the ratios and luminosity, consistent with previous studies of molecular abundances for some of the same species (namely, $N$(\ce{SO2})/$N$(\ce{CH3OH}), $N$(\ce{OCS})/$N$(\ce{CH3OH}), and $N$(\ce{CH3OCH3})/$N$(\ce{CH3OH})) in hot cores spanning both low- and high-mass protostars \citep{Chen2023, Santos2024_ALMAGAL}. One explanation for the lack of observed correlation is that the bulk of these molecules originates during the cold, dense prestellar phase, prior to the onset of star formation, such that their abundances are largely independent of protostellar mass or radiation field. However, we caution that this interpretation is not unique. Differential chemical processing and other source-to-source variations could weaken or obscure an underlying correlation with luminosity. Recovering the same null result using two chemically distinct denominators, \ce{CH3OH} and \ce{H2O}, argues against the absence of a trend being caused solely by processing specific to either denominator. Nevertheless, sufficiently large source-to-source scatter, particularly in the shared numerator, could obscure a luminosity dependence in both ratios.

\subsection{Abundance distributions}
\label{sec:H2O_vs_CH3OH}

For each target species (\ce{SO2}, \ce{OCS}, \ce{CH3OCH3}, and \ce{t-HCOOH}), we compare abundance distributions across the sample relative to both \ce{H2O} and \ce{CH3OH} to provide insight into formation timescales: molecules formed during similar evolutionary stages should experience similar local conditions (e.g., ice composition, temperature, radiation field) and consequently exhibit more tightly correlated abundances---reflected in a narrower spread of their ratios---than those formed at different stages. This logic has previously been applied for ice absorption features (e.g., \citealt{Oberg2011}), and is extended here for the first time to gas-phase observations. 

The abundance scatter is quantified using a spread factor, $f$, defined as $10^{\sigma_\mathrm{dex}}$, where $\sigma_\mathrm{dex}$ is the 1$\sigma$ standard deviation measured in $\log_{10}$ space. This transformation facilitates comparison if the abundance distributions are approximately lognormal. As a first-order check of this assumption, we apply Shapiro-Wilk tests to the abundance distributions in log space, with the caveat that the measurements are not fully independent. The standard criterion for consistency with normality is $p > 0.05$, meaning that the null hypothesis cannot be rejected at the 5\% significance level; the corresponding $W$ statistic (ranging from 0 to 1, with 1 indicating perfect normality) is reported for completeness. We obtain $W \gtrsim 0.84$ with $p > 0.05$ for all abundance ratios except $N$(\ce{OCS})/$N$(\ce{CH3OH}). For that ratio, $W = 0.72$ and $p = 0.014$, indicating that the null hypothesis of normality in log space cannot be established at the 5\% significance level. This deviation may be
a reflection of the limited sample size.

To properly account for uncertainties as well as upper and lower limits in the $N$ ratios, we infer the spread factors using a Markov Chain Monte Carlo (MCMC) approach. We model the logarithmic abundance ratios as being drawn from a normal distribution with mean $\mu$ and intrinsic scatter $\sigma_\text{int}$ (our MCMC inference of $\sigma_{\rm dex}$). Detected ratios are described using Gaussian likelihoods that include both measurement uncertainties and intrinsic dispersion. Upper and lower limits are treated as exact censored constraints using cumulative and survival normal distributions. We adopt weakly informative priors: a broad Gaussian prior on $\mu$ and a log-uniform prior on $\sigma_\text{int}$. Posterior sampling is performed using the Python package \textit{emcee}. The resulting spread factors are shown in the lower-right corners of each subplot in Figure \ref{fig:N_N_L} and directly compared in Figure \ref{fig:f_nums}. Corner plots of the posteriors are presented in Appendix \ref{ap:corner}. 

To compare the intrinsic scatter between the two normalizations, we compute the posterior distribution of $\Delta\sigma_{\rm int} = \sigma_{\rm int}^{\rm H_2O} -\sigma_{\rm int}^{\rm CH_3OH}$ by subtracting the MCMC posterior samples of $\sigma_{\rm int}$ obtained from the two independent runs. The probability that the intrinsic scatter relative to \ce{H2O} is smaller than that relative to \ce{CH3OH} is then estimated as the fraction of posterior samples for which $\Delta\sigma_{\rm int} < 0$, that is:

\begin{equation}
\begin{aligned}
    &P(\sigma_{\rm int}^{\rm H_2O} < \sigma_{\rm int}^{\rm CH_3OH}) = 
    \frac{1}{N}\sum_{k=1}^{N} \delta_k, \\[6pt]
    &\delta_k = \begin{cases} 1 & \text{if } \sigma_{{\rm int},k}^{\rm H_2O} < 
    \sigma_{{\rm int},k}^{\rm CH_3OH}, \\ 0 & \text{otherwise.} \end{cases}
\end{aligned}
\label{eq:prob}
\end{equation}

\noindent where $N$ is the total number of posterior samples. This approach naturally propagates the full posterior uncertainty on $\sigma_{\rm int}$ into the comparison, without requiring any assumption about the shape of the posterior distribution of $\Delta\sigma_{\rm int}$ \citep{kruschke2013}.

The statistical interpretation of this comparison requires some care, as the two normalizations are not sampled symmetrically: while all 11 sources have detected \ce{H2O}, only six have detected \ce{CH3OH}. For the remaining five sources, the available upper and lower limits span $\gtrsim$1 order of magnitude and are therefore not strongly constraining. Consequently, the posteriors for the \ce{CH3OH}-normalized abundances are broadened not only by any intrinsic source-to-source scatter, but also by the limited information carried by these censored measurements. To assess whether this asymmetry influences our conclusions, we repeat the MCMC analysis using only the six sources with detections in both normalizations, thereby ensuring a symmetric comparison. The corresponding spread factors are also shown in Figure~\ref{fig:N_N_L} and compared in Figure~\ref{fig:f_nums}.

\begin{figure}[htb!]
    \centering
    \includegraphics[width=\linewidth]{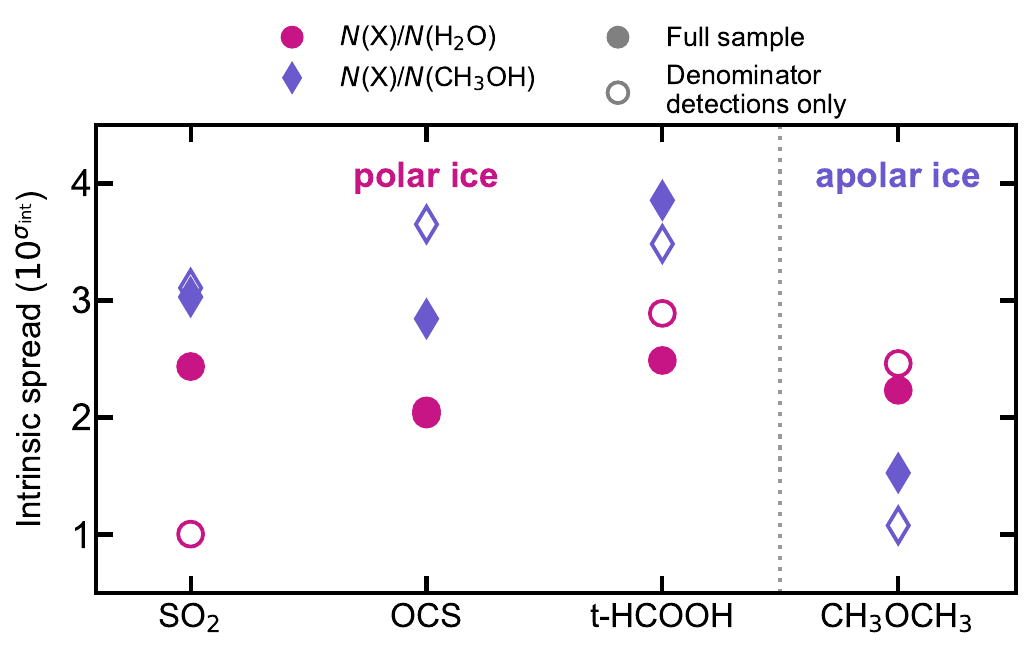}
    \caption{Spread factors for the different numerator/denominator combinations explored in this work, derived from the MCMC posterior of the intrinsic log-space scatter. Filled markers correspond to the full sample, while open markers indicate the subset of sources with detections in both \ce{H2O} and \ce{CH3OH}. Full posterior distributions are shown in Appendix~\ref{ap:corner}. The open pink marker for \ce{OCS} overlaps with the filled one.}
    \label{fig:f_nums}
\end{figure}

Beyond the statistical considerations discussed above, the inferred intrinsic dispersion may also be influenced by post-sublimation gas-phase processing, particularly for \ce{SO2}, for which efficient gas-phase reaction pathways become available at hot-core temperatures \citep{Hartquist1980, Vidal2018, vanGelder2021}. However, chemical models suggest that this additional source of scatter should generally be modest for the species explored here (i.e., no larger than $\sim5\times$ in the most extreme scenarios; \citealt{Garrod2022}, Espagnet et al. submitted). More importantly, both observations and models indicate that \ce{H2O} and \ce{CH3OH} undergo minimal reprocessing after sublimation \citep{Aikawa2008, Garrod2022, Slavicinska2024, Slavicinska2025_HDO}, meaning both species likely trace their respective ice abundances in the gas phase and act as stable reference scales. Consequently, any gas-phase processing that alters the abundance of a given numerator species would introduce scatter into its ratios with both water and methanol proportionally, and therefore should not significantly bias the comparison between \ce{H2O}- and \ce{CH3OH}-normalized abundance distributions.

Finally, episodic accretion bursts could, in principle, contribute to the intrinsic scatter, as they can trigger repeated ice sublimation and recondensation cycles that can affect local ice composition. However, such events are short-lived \citep[$\lesssim$100 yr;][]{Audard2014} and only affect a limited radius, such that the bulk of the ice farther out in the envelope may remain largely unaffected. The net result on the ice morphology over multiple burst cycles is difficult to predict a priori, and is an interesting topic for a future dedicated study. Nevertheless, even for the fraction of ice that is affected, because \ce{H2O} and \ce{CH3OH} have similar binding energies, their sublimation and recondensation occur on similar spatial scales and any resulting redistribution would affect both species comparably. As a result, while episodic bursts could still contribute to the overall scatter, they should not preferentially bias one ratio over the other, and the comparison between the two denominators remains valid.
\section{Discussion} 
\label{sec:discussion}

\subsection{\ce{SO2} and \ce{OCS}: implications for sulfur ice chemistry}

For \ce{SO2} and \ce{OCS}, the spread factors of the full sample relative to \ce{H2O} (respectively, $f_\mathrm{full}$=2.44 and 2.06) are substantially smaller than those relative to \ce{CH3OH} (respectively, $f_\mathrm{full}$=3.03 and 2.84). The posterior distributions yield probabilities ($P$, defined in Equation~\ref{eq:prob}) of 74\% and 83\% that the intrinsic scatter relative to \ce{H2O} is smaller than that relative to \ce{CH3OH}. The detections-only subset preserves this trend: spread factors relative to \ce{H2O} ($f_\mathrm{det} = 1.00$ and $2.03$) remain substantially smaller than those relative to \ce{CH3OH} ($f_\mathrm{det} = 3.11$ and $3.65$), with posterior probabilities of 99\% and 86\%, respectively. The stronger preference in the detections-only subset is likely due, at least in part, to the removal of the asymmetry introduced by the \ce{CH3OH} limits. In the case of \ce{SO2}, we also cannot rule out a contribution from unresolved jet emission in some of the sources lacking \ce{^{13}CH3OH} coverage, where the \ce{SO2} line profiles show mild asymmetry (SerpS-MM18a, Ser-emb 11W, HOPS-108). If such jet contamination is indeed present in these sources, its removal would provide an additional explanation to the stronger trend seen in the detections-only subset. However, with only six sources, these posterior distributions are more sensitive to individual measurements and therefore more susceptible to small-number statistics.

The same qualitative behavior is recovered under both additional test cases of the full sample (see Appendix \ref{ap:fixed_Tex_area_corr}). When uncertainties associated with the excitation temperature are included, the posterior probabilities that the intrinsic scatter relative to \ce{H2O} is smaller than that relative to \ce{CH3OH} are 66\% and 79\% for \ce{SO2} and \ce{OCS}, respectively. Likewise, adopting binding-energy-dependent emitting regions yields corresponding probabilities of 70\% and 74\%. Both tests yield somewhat weaker probabilities, as expected, because the adopted $T_{\rm ex}$ range of $100-250$~K and emitting sizes represent boundary cases and therefore may overestimate the associated uncertainties. A larger sample with better constrained $T_{\rm ex}$ would be required to establish these trends at the 2$\sigma$ significance level across all scenarios. Nevertheless, the persistence of the directional preference under the different assumptions and across both sample selections lends credibility to the trend being physical rather than a statistical artifact.

If this trend reflects a physical difference, this would suggest that the formation timescales of both \ce{SO2} and \ce{OCS} are more closely aligned with that of \ce{H2O} than with \ce{CH3OH}, such that the bulk of these species, or their precursors, form in the water-rich ice phase. This does not preclude continued formation at later stages of ice evolution, but such contributions are likely to be secondary. For \ce{SO2}, this interpretation is in line with laboratory and chemical modeling studies suggesting that its ice formation proceeds primarily through solid-state reactions of \ce{SO} with \ce{O}, \ce{O2}, or \ce{OH}; while \ce{SO}, in turn, forms on grain surfaces via reactions of adsorbed atomic S or HS radicals with likewise \ce{O}, \ce{O2}, or \ce{OH} \citep{Smardzewski1978, Moore2007, Ferrante2008, Chen2015, Vidal2017}. These pathways require abundant reactive oxygen species (e.g., O, OH), consistent with formation concurrent with \ce{H2O} ice during the early phase of ice mantle growth---a window that progressively closes as volatile oxygen is incorporated into water ice \citep{Oberg2021}.

Similarly, \ce{OCS} ice formation is commonly attributed to reactions between CO ice and atomic S \citep{Ferrante2008, JimenezEscobar2014, Chen2015}, and more recently has also been proposed to form via reactions involving CO and SH radicals \citep{Santos2024_OCS}. Efficient production of OCS therefore requires an abundant supply of atomic S or HS radicals, which are expected to be more prevalent during the earlier stages of cloud evolution, before volatile sulfur becomes locked into \ce{H2S} or other ice species \citep{Garrod2007, Ceccarelli2014, Laas2019}. Although CO is also required, the decline in atomic S and SH abundances at later, denser stages---when CO freeze-out becomes significant---may suppress \ce{OCS} formation, as sulfur becomes the limiting reactant. This scenario would be similar to the formation of \ce{CO2} ice, which is thought to occur primarily within the water-rich ice layer via reactions between CO and OH (e.g., \citealt{Oba2010, Ioppolo2011, Molpeceres2023}). 

In infrared observations toward protostars, \ce{OCS} has been detected along multiple lines of sight via its 4.90 $\mu$m absorption feature \citep{Palumbo1995, Boogert2015, Boogert2022}, while \ce{SO2} ice has long been proposed as the carrier of the 7.48 $\mu$m absorption band \citep{Boogert1997, Boogert2015, Rocha2024, Gross2026}. Both \ce{OCS} and \ce{SO2} ice features are often well reproduced by laboratory spectra of these species embedded in \ce{CH3OH}-rich matrices, which may seem inconsistent with our inference of predominantly early formation. However, similar spectral profiles can arise in substantially different ice environments. For example, \cite{Boogert2022} find that, for \ce{OCS}, the best match in peak position and FWHM is in fact obtained for proton-irradiated CO:\ce{H2S} ices. One caveat is that the irradiated comparison spectra used in \cite{Boogert2022} are derived from reflection–absorption infrared spectroscopy, which can introduce differences in band profiles relative to transmission measurements. Nevertheless, such effects are generally most pronounced for species exhibiting strong collective dielectric behavior, such as CO and CO$_2$, and are not typically observed to produce large band-profile changes for other species, including \ce{H2O}, \ce{CH3OH}, \ce{NH3}, \ce{CH4}, and \ce{H2S} \citep{Gonzalez-Diaz2025}. Furthermore, \cite{Slavicinska2025_OCS} find that \ce{OCS} ice mixtures with \ce{CH3OH} and \ce{H2O} at comparable ratios (or with moderately enhanced \ce{CH3OH} abundances), as well as thermally processed \ce{OCS}:\ce{CO}:\ce{H2S} mixtures, can reproduce the observations that lie toward the blueshifted side of the distribution. Similarly, \cite{Gross2026} find that \ce{SO2} mixed in \ce{H2O}, rather than \ce{CH3OH}, provides the best fit to JWST ice spectra toward four Class 0 protostars. The key point is that spectral profiles of ices are intricately influenced by molecular bonding arrangements, which allows different chemical environments to produce similar net spectral effects. Consequently, simplified ice analogues may not uniquely constrain formation conditions. Expanding toward more chemically representative laboratory mixtures containing \ce{OCS} and \ce{SO2} will help enable a more robust interpretation of their infrared absorption features. In particular, the inclusion of \ce{CO2} in ice mixtures may significantly influence the bonding structure within the polar ice layer.

\subsection{\ce{t-HCOOH} and \ce{CH3OCH3}: distinguishing water- and methanol-ice mediated COM formation}

Similar to the sulfur-bearing species, \ce{t-HCOOH} shows a smaller spread factor for the full sample relative to \ce{H2O} ($f_\mathrm{full} = 2.49$) than to \ce{CH3OH} ($f_\mathrm{full} = 3.86$), with an 85\% posterior probability that the intrinsic scatter relative to \ce{H2O} is smaller. Conversely, \ce{CH3OCH3} shows a smaller spread factor relative to \ce{CH3OH} ($f_\mathrm{full} = 1.53$) than to \ce{H2O} ($f_\mathrm{full} = 2.23$), with a 91\% posterior probability that the intrinsic scatter relative to \ce{CH3OH} is smaller. In the detections-only subset, the preference for \ce{CH3OH} as the tighter reference is preserved and becomes more pronounced for \ce{CH3OCH3}, with $f_\mathrm{det}=1.08$ and 2.46 relative to \ce{CH3OH} and \ce{H2O}, respectively, and a posterior probability of 96\%. For \ce{t-HCOOH}, the directional trend is retained but weakens, with $f_\mathrm{det}=2.89$ and 3.48 relative to \ce{H2O} and \ce{CH3OH}, respectively, corresponding to a posterior probability of 63\%. This reduction in significance may simply reflect the reduced statistical power of the detections-only sample, although it could also indicate that the preference is intrinsically weaker than for the other species targeted here. This weaker preference may also partly reflect the additional systematic uncertainty associated with IRAS16293B (yellow marker), whose non-\ce{H2O} column densities are adopted from the PILS survey using a different frequency setup; indeed, excluding this source strengthens the preference to $\sim$96\%. The other ratios are only marginally affected by excluding IRAS16293B, as this source does not dominate their inferred scatter.

The additional test cases are consistent with the trends found in the fiducial analysis (see Appendix \ref{ap:fixed_Tex_area_corr}). For \ce{CH3OCH3}, the preference for \ce{CH3OH} remains strong when accounting for excitation-temperature uncertainties (90\%) and binding-energy-dependent emitting regions (90\%). For \ce{t-HCOOH}, the corresponding probabilities of the preference for \ce{H2O} are 84\% and 75\%, such that the directional preference is likewise preserved under these alternative assumptions. The consistency of the preferred denominator across the different analysis variants supports the interpretation that the observed differences have a physical origin. Nevertheless, we reiterate that a larger sample will be required to establish these trends at the $2\sigma$ significance level.

These results suggest that the majority of \ce{t-HCOOH} forms contemporaneously with \ce{H2O} ice, whereas the bulk of \ce{CH3OCH3} is primarily associated with the \ce{CH3OH}-rich ice matrix, forming on timescales later than \ce{H2O}. For \ce{CH3OCH3}, this is in line with models and observations that propose predominant formation via ice reactions involving the methylene radical (\ce{CH2}) and \ce{CH3OH} or its precursor radical \ce{CH3O} \citep{Garrod2022, Chen2023}. It is also plausible that \ce{CH3} radicals contribute to forming \ce{CH3OCH3} in the ice, particularly if those are produced within the \ce{CO}- or \ce{CH3OH}-rich phases (e.g., via photolysis of \ce{CH3OH}; \citealt{Oberg2016, Gutierrez-Quintanilla2021}). Formation pathways occurring contemporaneously with \ce{H2O} ice growth appear to be less important contributors. Gas-phase production following the sublimation of \ce{CH3OH} cannot be ruled out. However, such reactions are expected to scale with temperature and radiation field, yet, as discussed in Section~\ref{sec:n_ratios}, no trend is observed across more than two orders of magnitude in luminosity, disfavoring dominant gas-phase routes. A potential concern is that if \ce{CH3OCH3} forms from \ce{CH3OH} in the gas phase, both species might scale together, masking any luminosity dependence. The \ce{CH3OCH3}/\ce{H2O} ratio provides a more robust diagnostic, since \ce{H2O} is not involved in these pathways and is thought to largely trace its ice abundance. Any luminosity dependence introduced by gas-phase chemistry should therefore be more apparent in this ratio, yet no such trend is observed. Moreover, JWST observations of ices toward low-mass protostars report \ce{CH3OCH3}/\ce{H2O} abundance ratios of $\sim$0.002--0.01 \citep{Chen2024, vanDishoeck2025, Gieser2026}, in good agreement with the gaseous \ce{CH3OCH3}/\ce{H2O} abundances derived in this work. Although a secure identification of \ce{CH3OCH3} in interstellar ices remains challenging and subject to ongoing debate, this agreement is consistent with a scenario in which the observed \ce{CH3OCH3} gas forms predominantly in the ice and undergoes limited post-desorption processing.

For formic acid, several formation pathways have been proposed. These include energetic processing of \ce{H2O}:CO ice mixtures \citep{Hudson1999, Watanabe2007, Bennett2011}, as well as reactions involving \ce{O} and CO with atomic H through hydrogenation of the \ce{HOCO} intermediate \citep{Goumans2008, Ioppolo2011_HCOOH, Molpeceres2025}, both of which imply formation within the polar ice layer. These mechanisms are favored by our observational results. Alternatively, \ce{HCOOH} formation via reactions between \ce{HCO} and \ce{OH} radicals has also been proposed, with these radicals produced either through atom- and radical-induced processes \citep{Qasim2019} or via energetic processing of \ce{CH3OH}- and \ce{H2CO}-containing ices \citep{Oberg2009_UV_CH3OH, Butscher2016, Inostroza-Pino2024}. These latter mechanisms are typically associated with the apolar ice phase and are therefore unlikely to account for the majority of the observed \ce{HCOOH} abundance. Conversely, \ce{HCO} and \ce{OH} radicals may also be produced within the \ce{H2O}-rich phase, for example via atom-addition reactions similar to those leading to the \ce{HOCO} complex. In that case, the same chemistry could instead contribute substantially to the observed \ce{HCOOH} abundance within the polar ice layer.

The distinction between early and late COM formation has important implications for their subsequent evolution. While \ce{H2O} ice is generally thought to remain largely pristine until incorporation into comets (e.g., \citealt{Jorgensen2010, Tobin2023, Leemker2025}), the CO- and methanol-rich ice phases are more susceptible to chemical processing during protostellar collapse and planetesimal formation (e.g., \citealt{Visser2009, Oberg2011, Drozdovskaya2014, Bergner2024}). COMs formed in the \ce{H2O}-rich phase may therefore be more efficiently inherited into planetesimals, whereas those formed in later, methanol-rich ices are more likely to undergo partial destruction, as further discussed in Section~\ref{sec:protostars_comets}.

\subsection{Protostars vs comets}
\label{sec:protostars_comets}

\begin{figure*}[htb!]
    \centering
    \includegraphics[width=0.7\linewidth]{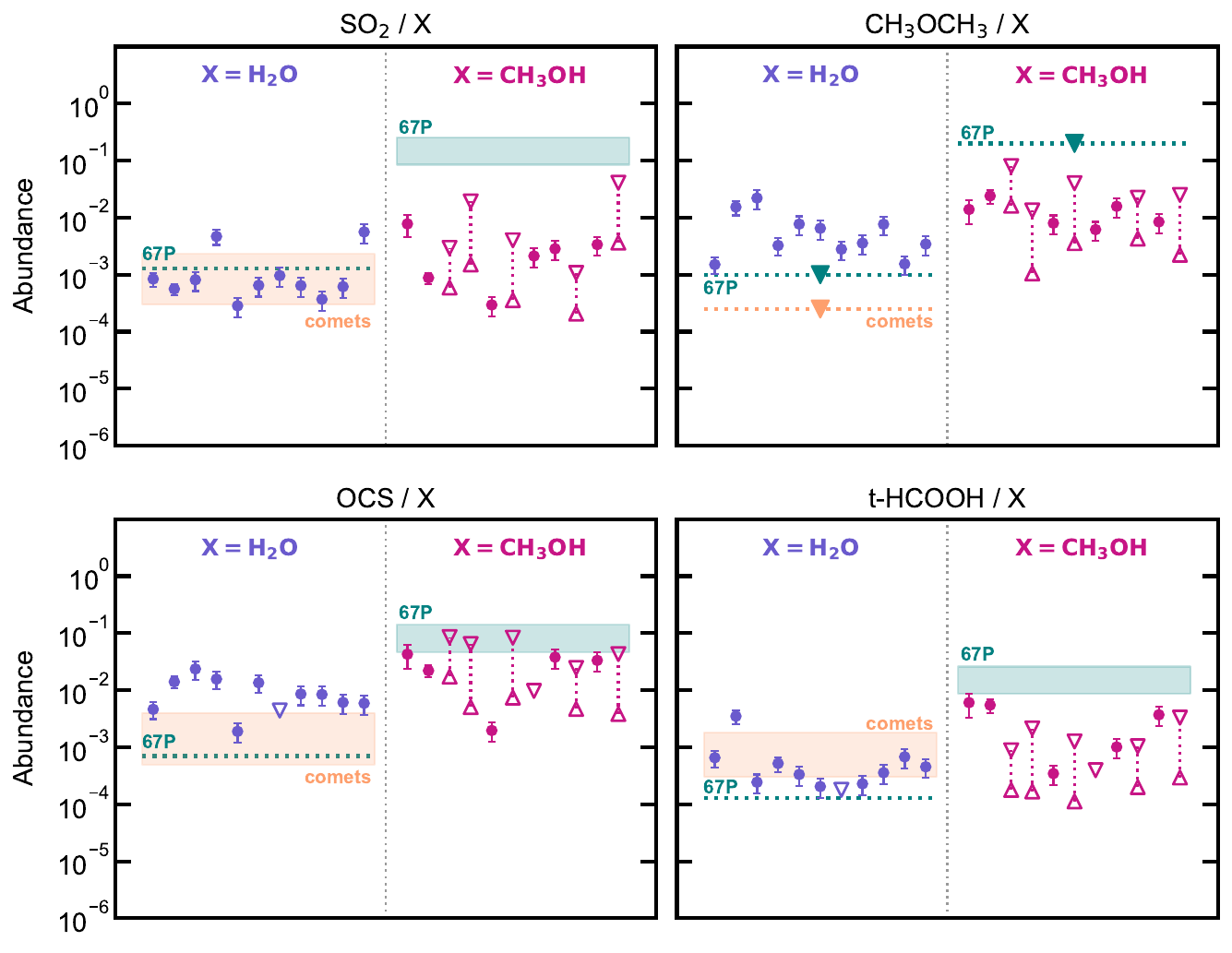}
    \caption{Comparison of molecular abundance ratios derived in this work (markers) with cometary values (shaded regions and dotted lines). Upper and lower limits are represented by downward- and upward-pointing triangles, respectively, and error bars correspond to $2\sigma$ uncertainties. Cometary ratios from radio observations are shown in orange, and measurements for comet 67P/Churyumov–Gerasimenko from the Rosetta mission are shown in green (\citealt{Rubin2019, Biver2024} and references therein). Sources are ordered by increasing bolometric luminosity along the horizontal axis, but the spacing is not to scale.}
    \label{fig:comp_comets}
\end{figure*}

Figure \ref{fig:comp_comets} compares the molecular abundance ratios derived in this work with those measured in comets from radio observations and from in situ mass spectrometry of comet 67P/Churyumov–Gerasimenko by the Rosetta mission. In terms of absolute values, the ratios relative to \ce{H2O} generally show better agreement with cometary abundances than those relative to \ce{CH3OH}, with the exception of \ce{CH3OCH3}. Since water is the dominant ice constituent and is likely largely inherited from the molecular cloud phase to later evolutionary stages (as suggested by D/H ratio measurements across different environments; \citealt{Jensen2019, Jensen2021, Tobin2023, Andreu2023, Slavicinska2024, Slavicinska2025_HDO, Leemker2025}), it provides a physically motivated reference species for comparisons across star- and planet-forming regions. The improved agreement between hot cores and comets when normalizing to \ce{H2O} is consistent with this rationale. It also serves as supporting evidence that hot-core gas-phase \ce{H2O} column densities are representative of the underlying ice reservoir. In other words, the consistent D/H ratios across stages is unlikely to arise from uniform gas-phase reprocessing of the isotopologues H$_2$$^{18}$O---from which \ce{H2O} is inferred in these studies---and \ce{HDO}, but instead likely reflects the preservation of the bulk water ice composition. This contrasts with earlier studies that reported gas-phase \ce{H2O}/\ce{H2} abundances in hot cores orders of magnitude below expectations from ice compositions; however, these discrepancies may arise from uncertainties in the \ce{H2} normalization, rather than reflecting a true depletion of water (e.g., \citealt{vanDishoeck2021}). The agreement between the absolute column density ratios inferred here w.r.t. \ce{H2O} and the ranges observed in cometary ices suggests a significant degree of chemical inheritance of \ce{SO2}, \ce{OCS}, and \ce{HCOOH} from interstellar ices to cometary material. In particular, as major volatile sulfur carriers, \ce{SO2} and \ce{OCS} may contribute to setting the volatile sulfur budget of forming planets.

In contrast, \ce{CH3OH} has been proposed to undergo partial chemical destruction prior to incorporation into planetesimals \citep{Oberg2011, Drozdovskaya2014, Furuya2014}, which could explain why cometary ratios relative to \ce{CH3OH} in Figure \ref{fig:N_N_L} are systematically higher than the hot-core values. This direct comparison between the two reference molecules suggests that variations in the denominator, rather than in the numerator species, drive the discrepancy. The exception is \ce{CH3OCH3}, for which the cometary upper limits relative to \ce{H2O} are more stringent than those relative to \ce{CH3OH} and lie significantly below most hot-core gas-phase detections. This may indicate that \ce{CH3OCH3}, like \ce{CH3OH}, is at least partially destroyed prior to incorporation into planetesimals.

\section{Conclusions} 
\label{sec:conc}

This work introduces a new empirical framework to constrain the formation epoch of interstellar ices by comparing the abundance distributions of thermally sublimated species in hot cores relative to two reference molecules, \ce{H2O} and \ce{CH3OH}. As an initial exploration, we apply this method to archival ALMA observations of 11 low- to intermediate-mass protostars spanning multiple star-forming regions, resulting in the largest compilation to date of H$_2$$^{18}$O detections tracing sublimated ices in low- and intermediate-mass protostars. We focus on \ce{OCS}, \ce{SO2}, \ce{t-HCOOH}, and \ce{CH3OCH3} as key species with poorly constrained formation timescales. Our main findings are as follows:

\begin{enumerate}

\item $N$(\ce{SO2}), $N$(\ce{OCS}), and $N$(\ce{t-HCOOH}) exhibit smaller scatter relative to $N$(\ce{H2O}) than to $N$(\ce{CH3OH}), consistent with formation predominately during early prestellar stages alongside the bulk of the \ce{H2O} ice. Thus the majority of \ce{SO2}, \ce{OCS}, and \ce{HCOOH} are inferred to form primarily in a polar ice matrix.

\item $N$(\ce{CH3OCH3}) shows the opposite behavior, with smaller scatter relative to $N$(\ce{CH3OH}). This suggests formation predominantly at later, denser stages following heavy CO freeze-out and therefore such ices are inferred to form primarily in an apolar or \ce{CH3OH}-rich ice layer.

\item Column density ratios of \ce{SO2}, \ce{OCS}, and \ce{t-HCOOH} relative to \ce{H2O} broadly agree with cometary ice abundances, suggesting substantial inheritance from these interstellar ices into cometary material.

\item Ratios relative to \ce{CH3OH} are systematically lower in hot cores than in comets, consistent with partial destruction of \ce{CH3OH} prior to incorporation into planetesimals. The same might also occur for \ce{CH3OCH3} ice.
\end{enumerate}

Overall, this framework provides an observational tool to empirically constrain the formation epochs of ice species, offering insights into when and where key volatiles form, with direct implications to their chemical evolution and eventual fate in planet-forming systems. Expanding this analysis to a larger and more uniform sample will be an important next step in establishing the statistical significance and general applicability of the framework. This work also highlights the importance of adopting physically motivated reference species in abundance comparisons. \ce{H2O}, as the dominant ice component and one that is largely preserved throughout star formation, offers a particularly robust normalization for tracing chemical inheritance from molecular clouds to planetary systems.

\begin{acknowledgments}
J.C.S. was supported by the Heising-Simons Foundation through a 51 Pegasi b Fellowship. A.C. received financial support from the European Research Council (ERC) under the European Union’s Horizon 2020 research and innovation programme (ERC Starting Grant “Chemtrip”, grant agreement No 949278). This paper makes use of the following ALMA data: 2017.1.00568.S, 2017.1.00693.S, 2019.1.00171.S, 2021.1.00319.S, 2023.1.01393.S. ALMA is a partnership of ESO (representing its member states), NSF (USA) and NINS (Japan), together with NRC (Canada), NSTC and ASIAA (Taiwan), and KASI (Republic of Korea), in cooperation with the Republic of Chile. The Joint ALMA Observatory is operated by ESO, AUI/NRAO and NAOJ. The National Radio Astronomy Observatory and Green Bank Observatory are facilities of the U.S. National Science Foundation operated under cooperative agreement by Associated Universities, Inc. CASSIS has been developed by IRAP-UPS/CNRS.
\end{acknowledgments}

\software{\texttt{Matplotlib} \citep{Hunter2007}, \texttt{NumPy} \citep{vanderWalt2011}, \texttt{Scipy} \citep{Virtanen2020}, \texttt{emcee} \citep{Foreman-Mackey2013}, \texttt{corner} \citep{Foreman-Mackey2016}.}


\appendix

\section{Additional information on observations}
\label{ap:obs}

Table~\ref{tab:CASA_pip} lists the CASA and pipeline versions used for calibration and imaging in each ALMA program utilized in this work; all sources within a given program used the same versions. Table \ref{tab:transitions_part1} summarizes the main spectral lines employed for the LTE modeling, consisting of the strongest and/or most isolated lines of the target species.

\begin{table*}[htb!]
\centering
\caption{CASA and pipeline versions for calibration and imaging.}
\begin{tabular}{ccccc}
\hline
Program         &   CASA version    &   Pipeline version\\
\hline
2017.1.00568.S  &   5.1.1-5         &   40896\\
2017.1.00693.S  &   5.1.1-5         &   40896$^{a}$\\
2019.1.00171.S  &   5.6.1-8         &   42866\\
2021.1.00319.S  &   6.2.1.7         &   2021.2.0.128\\
2023.1.01393.S  &   6.5.4.9         &   2023.1.0.124\\
\hline
\end{tabular}
\begin{minipage}{\textwidth}
\footnotesize
Notes: \\
$^{a}$ For B335, H$_2^{18}$O and SO$_2$ are from the dedicated SPW re-imaged with the NRAO service (pipeline 2025.1.0.36; Section \ref{subsec:mol_dets}).
\end{minipage}
\label{tab:CASA_pip}
\end{table*}

\begin{table*}[htb!]
    \centering
    \caption{Main covered transitions.}
    \begin{tabular}{ccccc}
    \hline
    Species         &   Transition              &   Frequency (MHz)     &   $E_\mathrm{up}$ (K) &   $A_\mathrm{ij}$ (s$^{-1}$)\\
    \hline
    \multicolumn{5}{c}{2017.1.00568.S}\\
    H$_2$$^{18}$O   & $3_{1,3}-2_{2,0}$         & 203407.520            & 203.68                & $4.81\times10^{-06}$ \\
    \hline
    \multicolumn{5}{c}{2017.1.00693.S}\\
    H$_2$$^{18}$O   & $3_{1,3}-2_{2,0}$         & 203407.520 & 203.68 & $4.81\times10^{-06}$ \\
    \ce{^{13}CH3OH} & $6_{3,3}-7_{2,5}$         & 202797.768 &  95.53 & $1.04\times10^{-05}$ \\
    \ce{OC^{34}S}   & $16-15$                   & 189830.342 &  77.44 & $1.98\times10^{-05}$ \\
    \ce{SO2}        & $12_{0,12}-11_{1,11}$     & 203391.550 &  70.12 & $8.80\times10^{-05}$ \\
    \ce{t-HCOOH}    & $9_{8,1}-8_{8,0}$         & 202413.745 & 251.79 & $1.94\times10^{-05}$ \\
    \ce{t-HCOOH}    & $9_{8,2}-8_{8,1}$         & 202413.745 & 251.79 & $1.94\times10^{-05}$ \\
    \ce{t-HCOOH}    & $9_{5,5}-8_{5,4}$         & 202449.793 & 128.03 & $6.39\times10^{-05}$ \\
    \ce{t-HCOOH}    & $9_{5,4}-8_{5,3}$         & 202449.815 & 128.03 & $6.39\times10^{-05}$ \\
    \ce{t-HCOOH}    & $9_{4,6}-8_{4,5}$         & 202527.114 &  99.44 & $7.43\times10^{-05}$ \\
    \ce{t-HCOOH}    & $9_{3,7}-8_{3,6}$         & 202654.139 &  77.21 & $8.24\times10^{-05}$ \\
    \ce{t-HCOOH}    & $9_{3,6}-8_{3,5}$         & 202815.212 &  77.23 & $8.26\times10^{-05}$ \\
    \ce{CH3OCH3}    & $11_{0,11,0}-10_{1,10,0}$ & 193196.422 & 58.96 & $4.90\times10^{-05}$ \\
    \ce{CH3OCH3}    & $11_{0,11,1}-10_{1,10,1}$ & 193196.615 & 58.96 & $4.90\times10^{-05}$ \\
    \ce{CH3OCH3}    & $11_{0,11,5}-10_{1,10,5}$ & 193196.808 & 58.96 & $4.90\times10^{-05}$ \\
    \ce{CH3OCH3}    & $11_{0,11,3}-10_{1,10,3}$ & 193196.808 & 58.96 & $4.90\times10^{-05}$ \\
    \ce{CH3OCH3}    & $13_{1,12,0}-12_{2,11,0}$ & 202490.594 & 86.00 & $2.76\times10^{-05}$ \\
    \ce{CH3OCH3}    & $13_{1,12,1}-12_{2,11,1}$ & 202491.596 & 86.00 & $2.76\times10^{-05}$ \\
    \ce{CH3OCH3}    & $11_{4,7,1}-11_{3,8,1}$   & 202723.164 & 82.60 & $3.98\times10^{-05}$ \\
    \ce{CH3OCH3}    & $3_{3,1,0}-2_{2,0,0}$     & 203383.069 & 18.12 & $5.90\times10^{-05}$ \\
    \ce{CH3OCH3}    & $16_{2,14,1}-15_{3,13,1}$ & 203626.755 & 131.80 & $1.67\times10^{-05}$ \\
    \hline
    \multicolumn{5}{c}{2019.1.00171.S}\\
    H$_2$$^{18}$O    & $3_{1,3}-2_{2,0}$       & 203407.520 & 203.68 & $4.81\times10^{-06}$ \\
    \ce{^{13}CH3OH} & $16_{4,12,0}-17_{3,14,0}$ & 204477.981 & 404.36 & $1.52\times10^{-05}$ \\
    \ce{^{13}CH3OH} & $19_{1,18,0}-19_{0,19,0}$ & 206170.671 & 451.36 & $3.06\times10^{-05}$ \\
    \ce{OCS}        & $17-16$                  & 206745.156 &  89.31 & $2.56\times10^{-05}$ \\
    \ce{SO2}        & $12_{0,12}-11_{1,11}$    & 203391.550 &  70.12 & $8.80\times10^{-05}$ \\
    \ce{SO2}        & $18_{3,15}-18_{2,16}$    & 204246.761 & 180.56 & $9.27\times10^{-05}$ \\
    \ce{SO2}        & $7_{4,4}-8_{3,5}$        & 204384.300 &  65.01 & $1.11\times10^{-05}$ \\
    \ce{SO2}        & $11_{2,10}-11_{1,11}$    & 205300.570 &  70.21 & $5.32\times10^{-05}$ \\
    \ce{t-HCOOH}    & $9_{2,7}-8_{2,6}$        & 205127.756 &  61.65 & $9.14\times10^{-05}$ \\
    \ce{CH3OCH3}    & $3_{3,1,1}-2_{2,0,1}$    & 203374.155 &  18.12 & $2.46\times10^{-05}$ \\
    \ce{CH3OCH3}    & $3_{3,1,0}-2_{2,0,0}$    & 203383.069 &  18.12 & $5.90\times10^{-05}$ \\
    \ce{CH3OCH3}    & $3_{3,0,1}-2_{2,0,1}$    & 203384.371 &  18.12 & $3.44\times10^{-05}$ \\
    \ce{CH3OCH3}    & $3_{3,1,3}-2_{2,0,3}$    & 203384.450 &  18.12 & $4.12\times10^{-05}$ \\
    \ce{CH3OCH3}    & $3_{3,0,3}-2_{2,1,3}$    & 203402.705 &  18.12 & $4.12\times10^{-05}$ \\
    \ce{CH3OCH3}    & $3_{3,1,1}-2_{2,1,1}$    & 203410.100 &  18.12 & $3.44\times10^{-05}$ \\
    \ce{CH3OCH3}    & $3_{3,0,1}-2_{2,1,1}$    & 203420.316 &  18.12 & $2.46\times10^{-05}$ \\
    \ce{CH3OCH3}    & $10_{4,6,1}-10_{3,7,1}$  & 203570.256 &  72.58 & $3.86\times10^{-05}$ \\
    \hline
    \end{tabular}
    \label{tab:transitions_part1}
\end{table*}

\begin{table*}[htb!]
    \ContinuedFloat
    \centering
    \caption{Main covered transitions (continued).}
    \begin{tabular}{ccccc}
    \hline
    Species & Transition & Frequency (MHz) & $E_\mathrm{up}$ (K) & $A_\mathrm{ij}$ (s$^{-1}$)\\
    \hline
    \multicolumn{5}{c}{2021.1.00319.S}\\
    H$_2$$^{18}$O   & $3_{1,3}-2_{2,0}$         & 203407.520 & 203.68 & $4.81\times10^{-06}$ \\
    \ce{^{13}CH3OH} & $5_{2,4,0}-6_{1,5,0}$     & 192825.762 &  71.78 & $1.19\times10^{-05}$ \\
    \ce{^{13}CH3OH} & $17_{1,16,0}-17_{0,17,0}$ & 193085.861 & 367.60 & $2.73\times10^{-05}$ \\
    \ce{^{13}CH3OH} & $19_{1,18,0}-19_{0,19,0}$ & 206170.671 & 451.36 & $3.06\times10^{-05}$ \\
    \ce{O^{13}CS}   & $16-15$                   & 193960.289 &  79.13 & $2.11\times10^{-05}$ \\
    \ce{OCS}        & $16-15$                   & 194586.433 &  79.38 & $2.13\times10^{-05}$ \\
    \ce{OCS}        & $17-16$                   & 206745.156 &  89.31 & $2.56\times10^{-05}$ \\
    \ce{SO2}        & $2_{2,0}-1_{1,1}$         & 192651.020 &  12.59 & $6.56\times10^{-05}$ \\
    \ce{SO2}        & $12_{0,12}-11_{1,11}$     & 203391.550 &  70.12 & $8.80\times10^{-05}$ \\
    \ce{SO2}        & $18_{3,15}-18_{2,16}$     & 204246.761 & 180.56 & $9.27\times10^{-05}$ \\
    \ce{t-HCOOH}    & $9_{1,9}-8_{1,8}$         & 194046.984 &  49.83 & $8.03\times10^{-05}$ \\
    \ce{CH3OCH3}    & $16_{4,12,1}-16_{3,13,1}$ & 191843.927 & 146.54 & $3.80\times10^{-05}$ \\
    \ce{CH3OCH3}    & $29_{3,26,1}-29_{2,27,1}$ & 192561.960 & 415.87 & $3.93\times10^{-05}$ \\
    \ce{CH3OCH3}    & $11_{0,11,0}-10_{1,10,0}$ & 193196.422 &  58.96 & $4.90\times10^{-05}$ \\
    \ce{CH3OCH3}    & $11_{0,11,1}-10_{1,10,1}$ & 193196.615 &  58.96 & $4.90\times10^{-05}$ \\
    \ce{CH3OCH3}    & $11_{0,11,5}-10_{1,10,5}$ & 193196.808 &  58.96 & $4.90\times10^{-05}$ \\
    \ce{CH3OCH3}    & $11_{0,11,3}-10_{1,10,3}$ & 193196.808 &  58.96 & $4.90\times10^{-05}$ \\
    \ce{CH3OCH3}    & $20_{3,18,1}-20_{2,19,1}$ & 194066.662 & 203.95 & $3.25\times10^{-05}$ \\
    \ce{CH3OCH3}    & $3_{3,0,1}-2_{2,1,1}$     & 203420.316 &  18.12 & $2.46\times10^{-05}$ \\
    \hline
    \multicolumn{5}{c}{2023.1.01393.S}\\
    H$_2$$^{18}$O        & $3_{1,3}-2_{2,0}$       & 203407.520 & 203.69 & $4.81\times10^{-06}$ \\
    CH$_3$$^{18}$OH      & $18_{3,16,0}-17_{4,13,0}$   & 192380.077 & 430.37 & $1.20\times10^{-05}$ \\
    CH$_3$$^{18}$OH      & $11_{5,6,1}-12_{4,9,1}$     & 204108.169 & 271.71 & $9.67\times10^{-06}$ \\
    CH$_3$$^{18}$OH      & $16_{3,14,1}-15_{4,12,1}$   & 204333.482 & 365.09 & $1.36\times10^{-05}$ \\
    \ce{CH3OH}           & $4_{1,4,6}-3_{1,3,6}$       & 192370.499 & 705.87 & $2.78\times10^{-05}$ \\
    \ce{CH3OH}           & $4_{2,3,6}-3_{2,2,6}$       & 192613.054 & 899.79 & $2.26\times10^{-05}$ \\
    \ce{CH3OH}           & $4_{2,2,6}-3_{2,1,6}$       & 192613.070 & 899.79 & $2.26\times10^{-05}$ \\
    \ce{CH3OH}           & $4_{1,3,7}-3_{1,2,7}$       & 192661.083 & 822.08 & $2.81\times10^{-05}$ \\
    \ce{CH3OH}           & $4_{3,1,6}-3_{3,0,6}$       & 192739.467 & 681.22 & $1.32\times10^{-05}$ \\
    \ce{O^{13}CS}        & $16-15$                     & 193960.289 &  79.13 & $2.11\times10^{-05}$ \\
    \ce{^{34}SO2}        & $3_{2,2}-2_{1,1}$           & 203225.140 &  14.99 & $6.20\times10^{-05}$ \\
    \ce{^{34}SO2}        & $16_{1,15}-16_{0,16}$       & 203504.269 & 130.31 & $4.70\times10^{-05}$ \\
    \ce{^{34}SO2}        & $12_{0,12}-11_{1,11}$       & 204136.228 &  69.87 & $9.02\times10^{-05}$ \\
    \ce{SO2}             & $2_{2,0}-1_{1,1}$           & 192651.020 &  12.59 & $6.56\times10^{-05}$ \\
    \ce{SO2}             & $12_{0,12}-11_{1,11}$       & 203391.550 &  70.12 & $8.80\times10^{-05}$ \\
    \ce{SO2}             & $18_{3,15}-18_{2,16}$       & 204246.761 & 180.56 & $9.27\times10^{-05}$ \\
    \ce{t-HCOOH}         & $9_{1,9}-8_{1,8}$           & 194046.984 &  49.83 & $8.03\times10^{-05}$ \\
    \ce{CH3OCH3}         & $20_{3,18,3}-20_{2,19,3}$   & 194064.118 & 203.95 & $3.25\times10^{-05}$ \\
    \ce{CH3OCH3}         & $20_{3,18,5}-20_{2,19,5}$   & 194064.118 & 203.95 & $3.25\times10^{-05}$ \\
    \ce{CH3OCH3}         & $20_{3,18,1}-20_{2,19,1}$   & 194066.662 & 203.95 & $3.25\times10^{-05}$ \\
    \ce{CH3OCH3}         & $20_{3,18,0}-20_{2,19,0}$   & 194069.207 & 203.95 & $3.25\times10^{-05}$ \\
    \ce{CH3OCH3}         & $3_{3,1,1}-2_{2,0,1}$       & 203374.155 &  18.12 & $2.46\times10^{-05}$ \\
    \ce{CH3OCH3}         & $3_{3,1,5}-2_{2,0,5}$       & 203375.753 &  18.12 & $5.90\times10^{-05}$ \\
    \ce{CH3OCH3}         & $3_{3,1,0}-2_{2,0,0}$       & 203383.069 &  18.12 & $5.90\times10^{-05}$ \\
    \ce{CH3OCH3}         & $3_{3,0,1}-2_{2,0,1}$       & 203384.371 &  18.12 & $3.44\times10^{-05}$ \\
    \ce{CH3OCH3}         & $3_{3,1,3}-2_{2,0,3}$       & 203384.450 &  18.12 & $4.12\times10^{-05}$ \\
    \ce{CH3OCH3}         & $10_{4,6,0}-10_{3,7,0}$     & 203573.191 &  72.58 & $3.93\times10^{-05}$ \\
    \ce{CH3OCH3}         & $10_{4,6,5}-10_{3,7,5}$     & 203566.037 &  72.58 & $3.93\times10^{-05}$ \\
    \ce{CH3OCH3}         & $16_{2,14,0}-15_{3,13,0}$   & 203624.920 & 131.80 & $1.67\times10^{-05}$ \\
    \ce{CH3OCH3}         & $16_{2,14,1}-15_{3,13,1}$   & 203626.755 & 131.80 & $1.67\times10^{-05}$ \\
    \ce{CH3OCH3}         & $16_{2,14,5}-15_{3,13,5}$   & 203628.589 & 131.80 & $1.67\times10^{-05}$ \\
    \ce{CH3OCH3}         & $16_{2,14,3}-15_{3,13,3}$   & 203628.594 & 131.80 & $1.67\times10^{-05}$ \\
    \hline
    \end{tabular}
    \label{tab:transitions_part2}
\end{table*}

\section{Fixed T$_{\rm ex}$ assumption and emitting area correction}
\label{ap:fixed_Tex_area_corr}

\begin{figure*}[htb!]
    \centering
    \includegraphics[width=\linewidth]{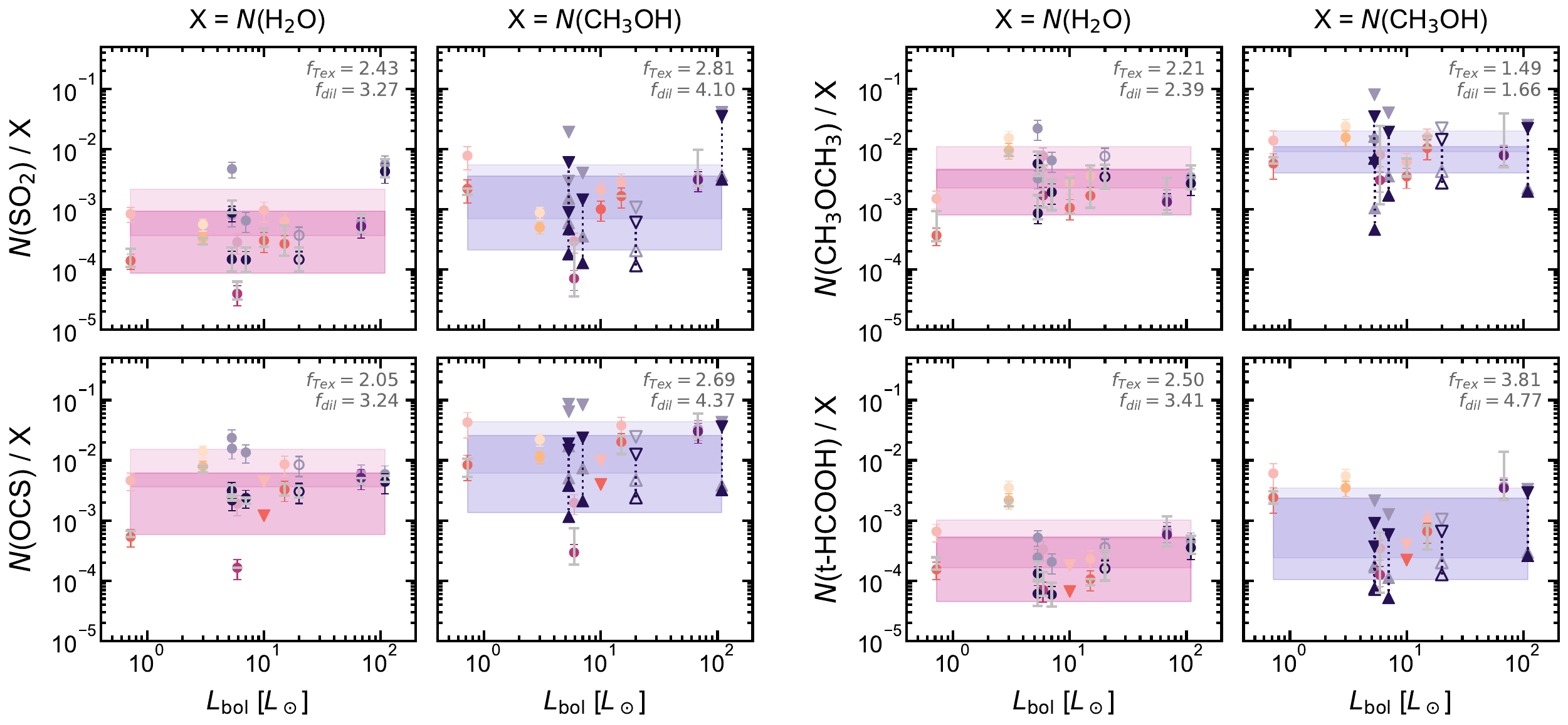}
    \caption{Same as Figure \ref{fig:N_N_L}, but including the full range of column density ratios obtained by assuming a fixed excitation temperature of T$_\mathrm{ex}=100-250$ K, shown as silver vertical lines. For IRAS16293-2422B (yellow marker), T$_\mathrm{ex}$ is only varied when $N(\ce{H2O})$ is involved, as the other column densities are adopted from the PILS ALMA survey with constrained $T_{\rm ex}$. Light-colored markers indicate the beam-filling ratios, and dark-colored markers indicate the adjusted ratios after accounting for molecule- and source-dependent beam dilution.}
    \label{fig:N_N_L_ap}
\end{figure*}

\begin{figure}[htb!]
    \centering
    \includegraphics[width=0.5\linewidth]{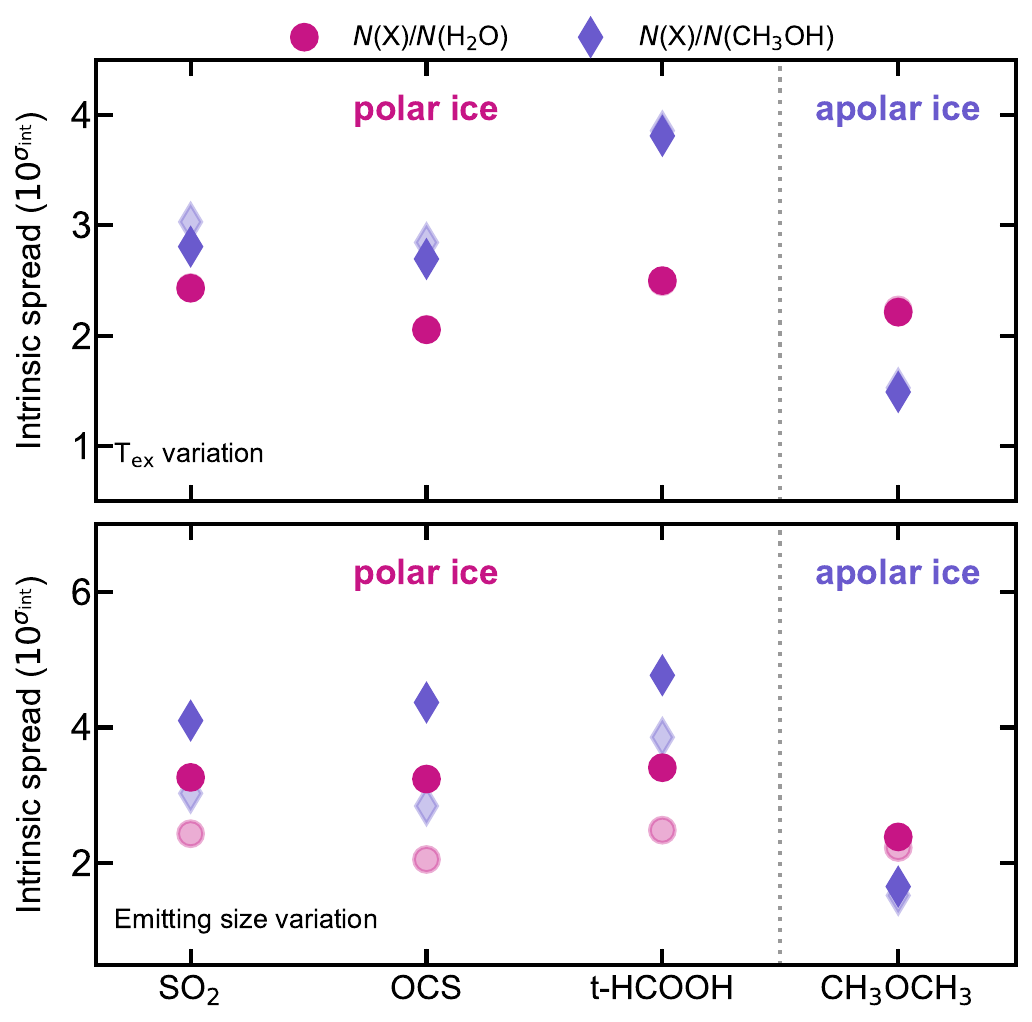}
    \caption{Same as Figure \ref{fig:f_nums} for the light-colored markers, while the dark filled markers correspond to $\sigma_\mathrm{int}$ derived when the measurement uncertainties are inflated in the MCMC likelihood to account for the $T_\mathrm{ex}=100$–$250$ K range (upper panel) and to $\sigma_\mathrm{int}$ derived from the adjusted ratios after accounting for molecule- and source-dependent beam dilution (lower panel).}
    \label{fig:f_nums_ap}
\end{figure}

Varying $T_\mathrm{ex}=100-250$ K results in column density ratios that typically deviate by $\lesssim1.6\times$ from their nominal values. Most ratios show this level of variation, although t-HCOOH/CH$_3$OH and especially CH$_3$OCH$_3$/CH$_3$OH are more sensitive because of the larger differences in their $E_\mathrm{up}$ values. For t-HCOOH/CH$_3$OH, four sources show discrepancies exceeding 1.6$\times$, with the most extreme case reaching $\lesssim4\times$. For CH$_3$OCH$_3$/CH$_3$OH, eight sources exceed the $1.6\times$ level, with a maximum deviation of $\lesssim6\times$. Figure \ref{fig:N_N_L_ap} shows the full range of column density ratios arising from assuming T$_\mathrm{ex}=100-250$ K (silver vertical lines). Figure \ref{fig:f_nums_ap} shows the spread factors derived when including the T$_\mathrm{ex}=100-250$ K range into the MCMC likelihood (upper panel). In all cases, these discrepancies do not affect the main conclusions.

Another potential confounding factor to the scatter in column density ratios is beam dilution. To assess its impact, we compute molecule- and source-specific beam correction factors under the assumption that species desorb at their intrinsic sublimation temperatures. We adopt a simple spherically symmetric envelope model with a power-law temperature structure and anchor the absolute sublimation radii to the empirical 100 K radius–luminosity relation from \cite{Bisschop2007} and \cite{vantHoff2022}: One important caveat is that this toy model neglects important characteristics of real inner envelopes, most notably the presence of a disk. This can significantly modify the local thermal structure.  Nevertheless, it remains useful as a first-order comparison.

Sublimation radii are scaled according to the envelope desorption temperatures of the species, estimated from first-order Polanyi–Wigner desorption simulations:

\begin{equation}
-\frac{dN}{dT} =\frac{\nu}{\beta_h}N
\exp\left(-\frac{E_\mathrm{b}}{T}\right),
\end{equation}

\noindent where $\nu$ is the pre-exponential factor (related to the vibrational frequency of the molecule in the adsorbate–surface potential well), $E_\mathrm{b}$ is the binding energy, and $\beta_h$ is the heating rate. We assume an intermediate protostellar warm-up rate (1 K per 1000 yr; \citealt{Garrod2006_MF, Garrod2022}) and the desorption parameters listed in Table~\ref{tab:BEs}. Where available, binding energies are adopted from \cite{Wakelam2017}; otherwise, they are estimated by scaling laboratory-measured peak desorption temperatures ($T_\mathrm{peak}$) relative to those of \ce{H2O} and \ce{CH3OH}. The sublimation temperature, $T_{\mathrm{subl}}$, is defined as the peak of the simulated desorption curve, and varies by $\lesssim$3$\%$ from the temperature at which 99\% of the ice has sublimated. Angular source sizes are estimated from the source distances. These are combined with the observational beam sizes to derive beam dilution correction factors for each molecule and source.

\begin{table}[htb!]
\caption{Assumed desorption parameters. $^{a}$}
\label{tab:BEs}
\centering
\begin{threeparttable}
    \begin{tabular}{lrr}
    \toprule
    Molecule & E$_\mathrm{b}$ (K) & Reference $^{b}$\\
    \midrule
    \ce{H2O}     & 5600 & [1]\\
    \ce{CH3OH}   & 5000 & [1]\\
    \ce{SO2}     & 3400 & [1]\\
    \ce{OCS}     & 2400 & [1]\\
    \ce{HCOOH}   & 3910 & Scaled from [2]\\
    \ce{CH3OCH3} & 3967 & Scaled from [2]\\
    \bottomrule
    \end{tabular}
    \begin{tablenotes}
        \footnotesize
        \item[$^{a}$] With $\nu=10^{12}$ s$^{-1}$ \citep{Wakelam2017}.
        \item[$^{b}$] [1]~\cite{Wakelam2017}; [2]~\cite{Ligterink2023}.
    \end{tablenotes}
\end{threeparttable}
\end{table}

\begin{table}
\caption{Estimated source sizes in arcsec with corresponding physical sizes (au) inside parentheses.}
\label{tab:source_sizes}
\begin{tabular}{lcccccc}
\toprule
Source & \ce{H2O} & \ce{CH3OH} & \ce{SO2} & \ce{OCS} & \ce{HCOOH} & \ce{CH3OCH3} \\
\midrule
B335 & 0.22 (22) & 0.30 (30) & 0.84 (84) & 2.16 (216) & 0.58 (58) & 0.56 (56) \\
BHR71-IRS1 & 0.50 (100) & 0.68 (136) & 1.93 (385) & 4.93 (986) & 1.32 (264) & 1.27 (254) \\
L483 & 0.41 (82) & 0.55 (111) & 1.57 (314) & 4.02 (805) & 1.08 (216) & 1.04 (207) \\
B1-c & 0.18 (59) & 0.25 (80) & 0.71 (227) & 1.81 (580) & 0.49 (155) & 0.47 (149) \\
SerpS-MM18a & 0.27 (116) & 0.36 (157) & 1.02 (445) & 2.61 (1138) & 0.70 (305) & 0.67 (293) \\
Serp-SMM1a & 0.62 (270) & 0.84 (366) & 2.38 (1038) & 6.09 (2657) & 1.63 (712) & 1.57 (684) \\
Ser-emb11W & 0.14 (59) & 0.19 (81) & 0.53 (229) & 1.34 (586) & 0.36 (157) & 0.35 (151) \\
HOPS108 & 0.16 (68) & 0.22 (93) & 0.63 (263) & 1.60 (673) & 0.43 (180) & 0.41 (173) \\
HOPS373 & 0.14 (60) & 0.19 (81) & 0.55 (229) & 1.40 (587) & 0.37 (157) & 0.36 (151) \\
IRAS16293-2422B & 0.37 (45) & 0.51 (61) & 1.44 (172) & 3.67 (441) & 0.98 (118) & 0.95 (113) \\
IRAS2A & 0.67 (213) & 0.90 (289) & 2.56 (820) & 6.56 (2098) & 1.76 (562) & 1.69 (540) \\
\bottomrule
\end{tabular}
\end{table}

The estimated emitting sizes for each molecule and source are listed in Table \ref{tab:source_sizes}. The impact of applying molecule- and source-dependent beam dilution factors is illustrated in Figure \ref{fig:N_N_L_ap}, with light-colored markers representing the beam-filling ratios, while dark-colored markers show the adjusted values. The corresponding spread factors are shown in Figure \ref{fig:f_nums_ap} (lower panel). The qualitative trends and relative scatter between denominators remain unchanged.

\section{Illustrative integrated intensity maps}
\label{ap:mom0s}

\begin{figure*}[htb!]
    \centering
    \includegraphics[width=0.5\linewidth]{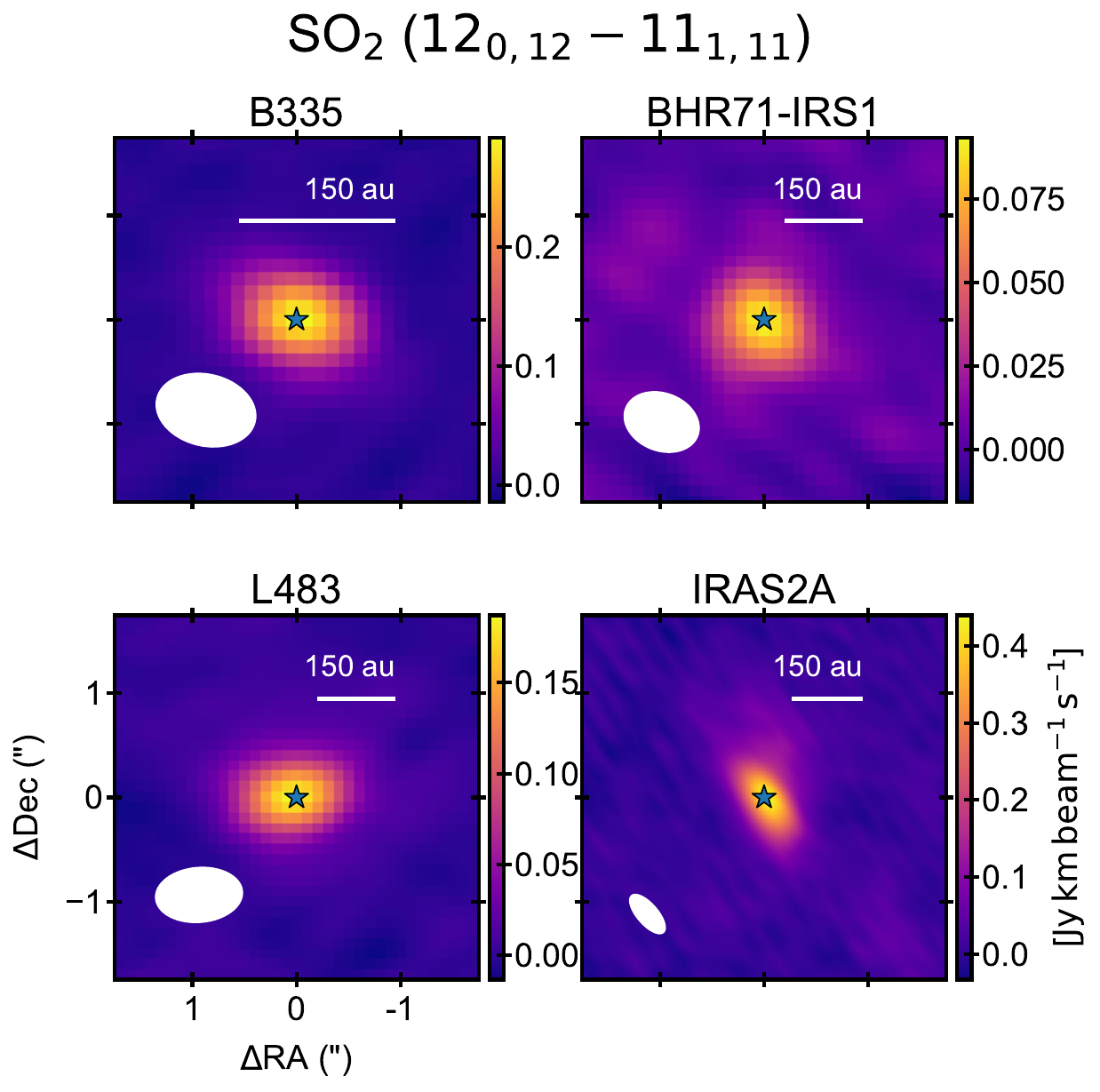}
    \caption{Same as Figure \ref{fig:mom0_H218O}, but for the SO$_2$ $12_{0,12}-11_{1,11}$ ($E_{\rm up} = 70.1$ K, $A_{\rm ij} = 8.8\times10^{-5}$ s$^{-1}$) line toward B335, BHR71-IRS1, L483, and IRAS2A.}
    \label{fig:mom0_SO2_1}
\end{figure*}

\begin{figure*}[htb!]
    \centering
    \includegraphics[width=0.5\linewidth]{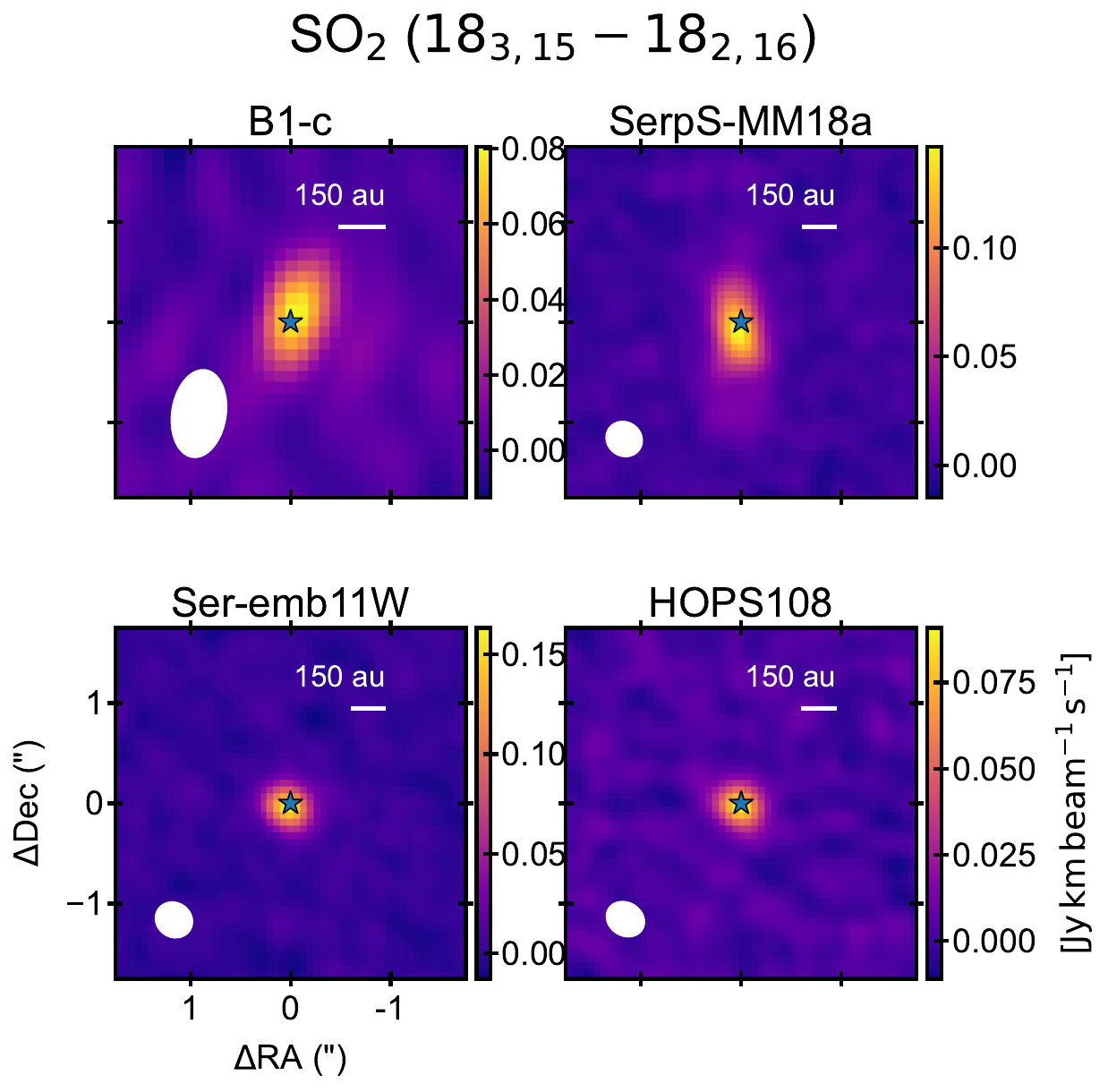}
    \caption{Same as Figure \ref{fig:mom0_H218O}, but for the SO$_2$ $18_{3,15}-18_{2,16}$ ($E_{\rm up} = 180.6$ K, $A_{\rm ij} = 9.3\times10^{-5}$ s$^{-1}$) line toward B1-c, SerpS-MM18a, Ser-emb11W, and HOPS108.}
    \label{fig:mom0_SO2_2}
\end{figure*}

All molecules studied here exhibit compact emission, with no evidence of substantial contribution from extended emission. To illustrate this, Figures \ref{fig:mom0_SO2_1} and \ref{fig:mom0_SO2_2} presents the integrated intensity maps of \ce{SO2} for the relevant sources.

\section{Line optical thickness}
\label{ap:line_tau}
We assess potential optical thickness for the main isotopologues detected in this work (i.e., \ce{SO2}, \ce{OCS}, \ce{t-HCOOH}, and \ce{CH3OCH3}) for sources in which the minor isotopologue was either not covered or not detected, as well as for \ce{^{13}CH3OH}, which may also be affected by optical depth. The H$_2$$^{18}$O isotopologue of water is optically thin in the transition covered here for typical inner envelope conditions (e.g., \citealt{Visser2013}).

This comparison is performed under two assumptions: (i) a scenario in which the emitting size is set by the sublimation radius inferred from the species’ binding energy, and (ii) a relatively more compact scenario in which the emission is as confined as that of \ce{H2O} (see Section~\ref{sec:n_ratios} and Appendix~\ref{ap:fixed_Tex_area_corr} for details on these two scenarios). For each transition, $\tau$ is obtained by matching the observed peak brightness temperature for a fixed excitation temperature ($T_{\rm ex} = 124$~K) and an assumed source size. The corresponding opacity correction, $C_\tau = \tau / (1 - e^{-\tau})$, is applied to the reference column densities $N_{\rm thin}$, which are derived under the assumption of optically thin, beam-filling emission ($\eta = 1$). In this procedure, the beam dilution factor $\eta$ is used only to infer $\tau$ from the observed brightness temperature, and no explicit correction of the column densities for beam dilution is applied.

In scenario (i), all transitions are consistent with optically thin emission, with $\tau \lesssim 0.3$. In scenario (ii), most transitions remain largely optically thin with $\tau \lesssim 0.4$, with the exceptions of \ce{SO2} in B335, \ce{OCS} in B1-c, and \ce{CH3OCH3} in Ser-emb11W, for which we derive $\tau \sim 0.44$, $0.96$, and $1.51$, respectively. For these cases, we adopt the \ce{H2O} sublimation front scenario when applying opacity corrections, in order to ensure consistency with the abundance ratio analysis. For transitions with $\tau \lesssim 0.4$, we retain the optically thin approximation, as the corresponding opacity corrections remain within the quoted uncertainties on the column densities. This holds even if $T_{\rm ex}$ varies between $100-250$ K. Furthermore, including the local continuum background changes $C_\tau$ by less than 2\% at the median and by at most 4\% in any individual case. In particular, the three transitions with $\tau>0.4$ all come from sources with $T_{\rm cont}<4$ K, such that their inferred optical depths and opacity corrections are unchanged by the local continuum background. We caution, however, that the optical-depth estimates depend on the luminosity-based sublimation radii adopted for the emitting areas (Appendix~\ref{ap:fixed_Tex_area_corr}). If inner structures such as disks reduce the true sublimation radii, the corresponding optical depths would be larger.


\section{Line fit results}
\label{ap:line_fits}

Table \ref{tab:fit_params} lists the $N$, FWHM, and $V_{\rm LSR}$ derived from the LTE model fits to the lines studied in this work. The column densities presented in this appendix are nominal values derived under the assumptions adopted throughout this work, including the excitation temperature, continuum treatment, and line opacity. The quoted uncertainties account for fitting and calibration uncertainties but do not encompass the full systematic uncertainty associated with these assumptions; the absolute column densities may therefore be more uncertain.

\begin{figure*}[htb!]
    \centering
    \includegraphics[width=\linewidth]{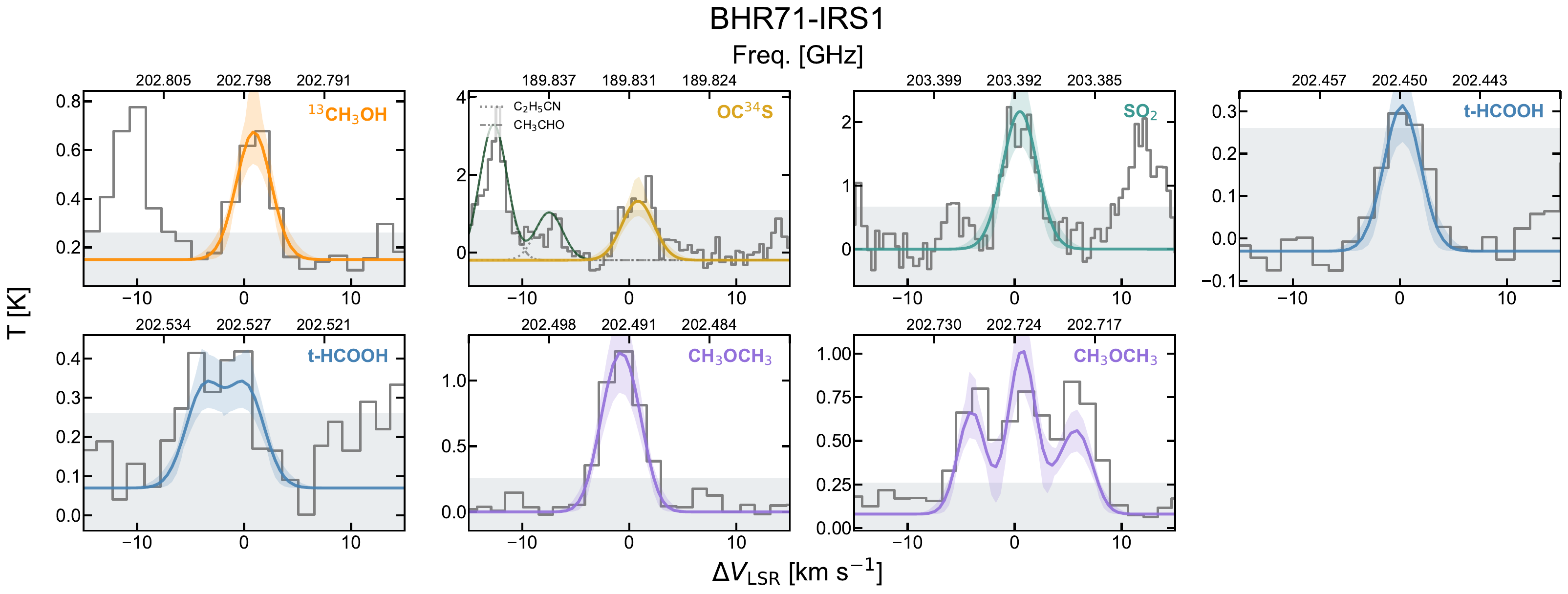}
    \caption{Same as Figure \ref{fig:other_dets_B335}, but for BHR71-IRS1.}
    \label{fig:other_dets_BHR71}
\end{figure*}

\begin{figure*}[htb!]
    \centering
    \includegraphics[width=\linewidth]{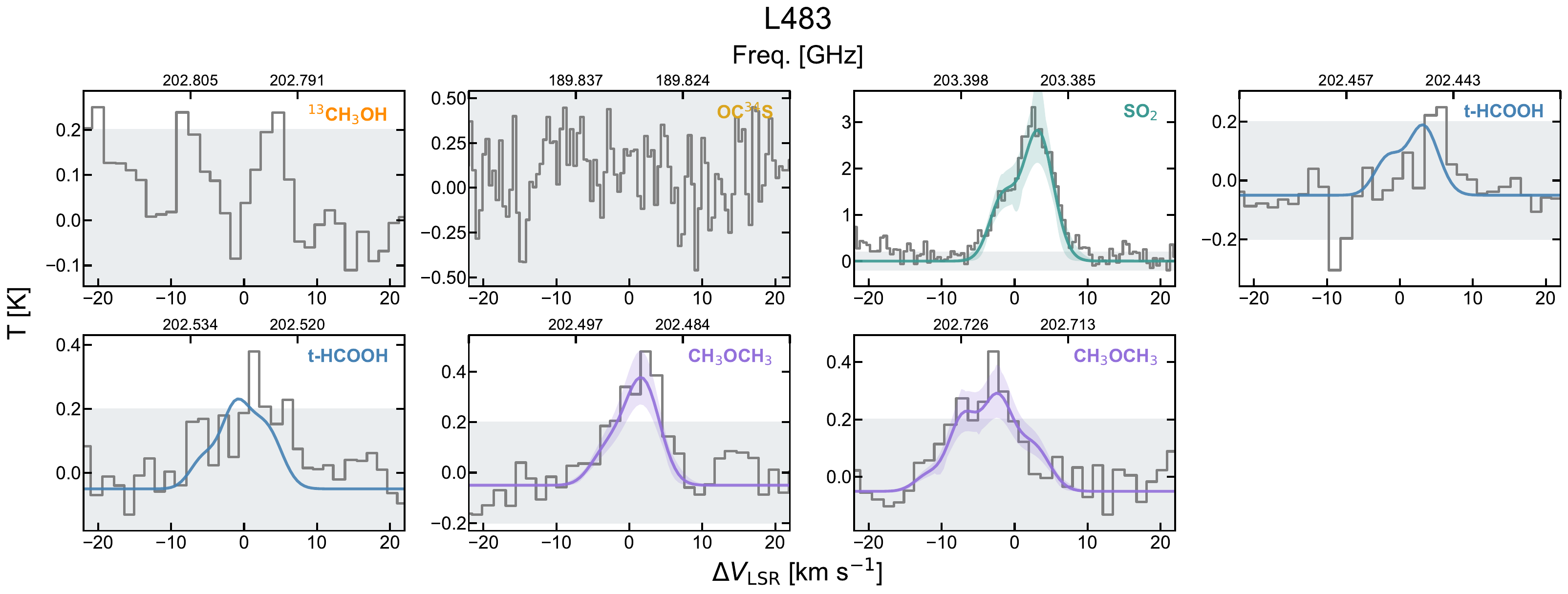}
    \caption{Same as Figure \ref{fig:other_dets_B335}, but for L483.}
    \label{fig:other_dets_L483}
\end{figure*}

\begin{figure*}[htb!]
    \centering
    \includegraphics[width=\linewidth]{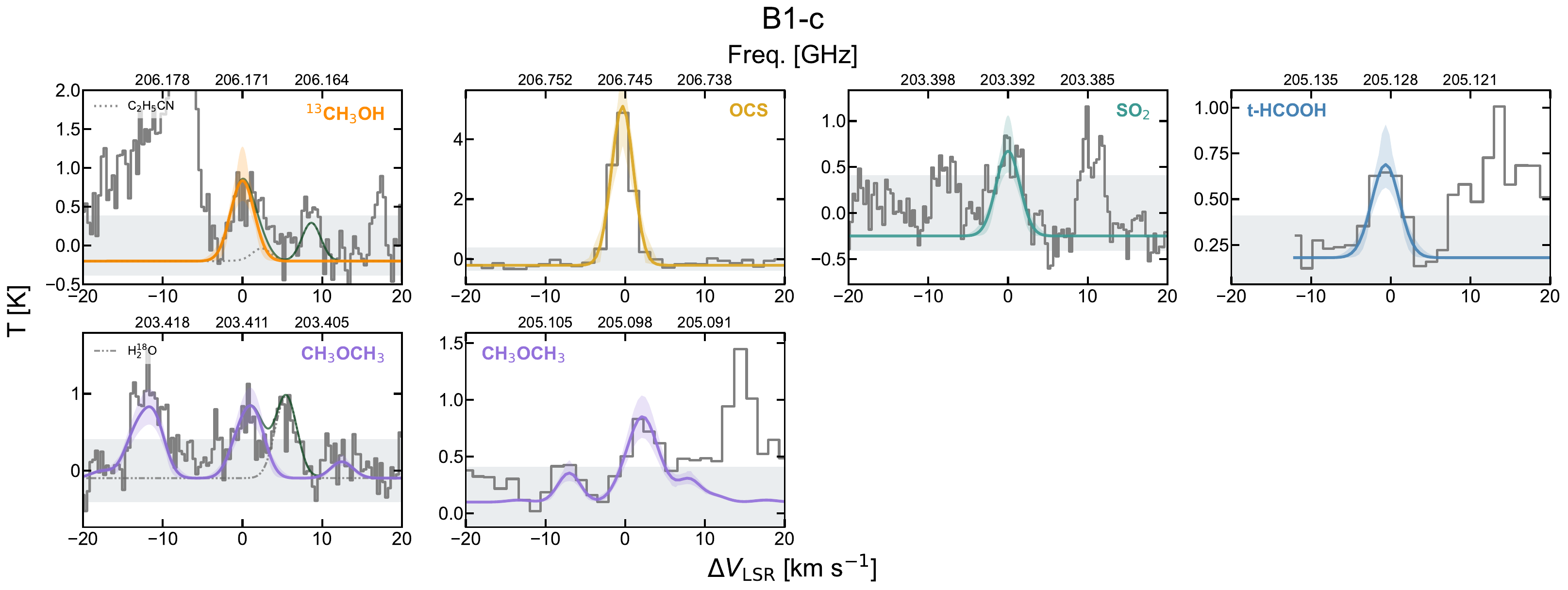}
    \caption{Same as Figure \ref{fig:other_dets_B335}, but for B1-c.}
    \label{fig:other_dets_B1-c}
\end{figure*}

\begin{figure*}[htb!]
    \centering
    \includegraphics[width=\linewidth]{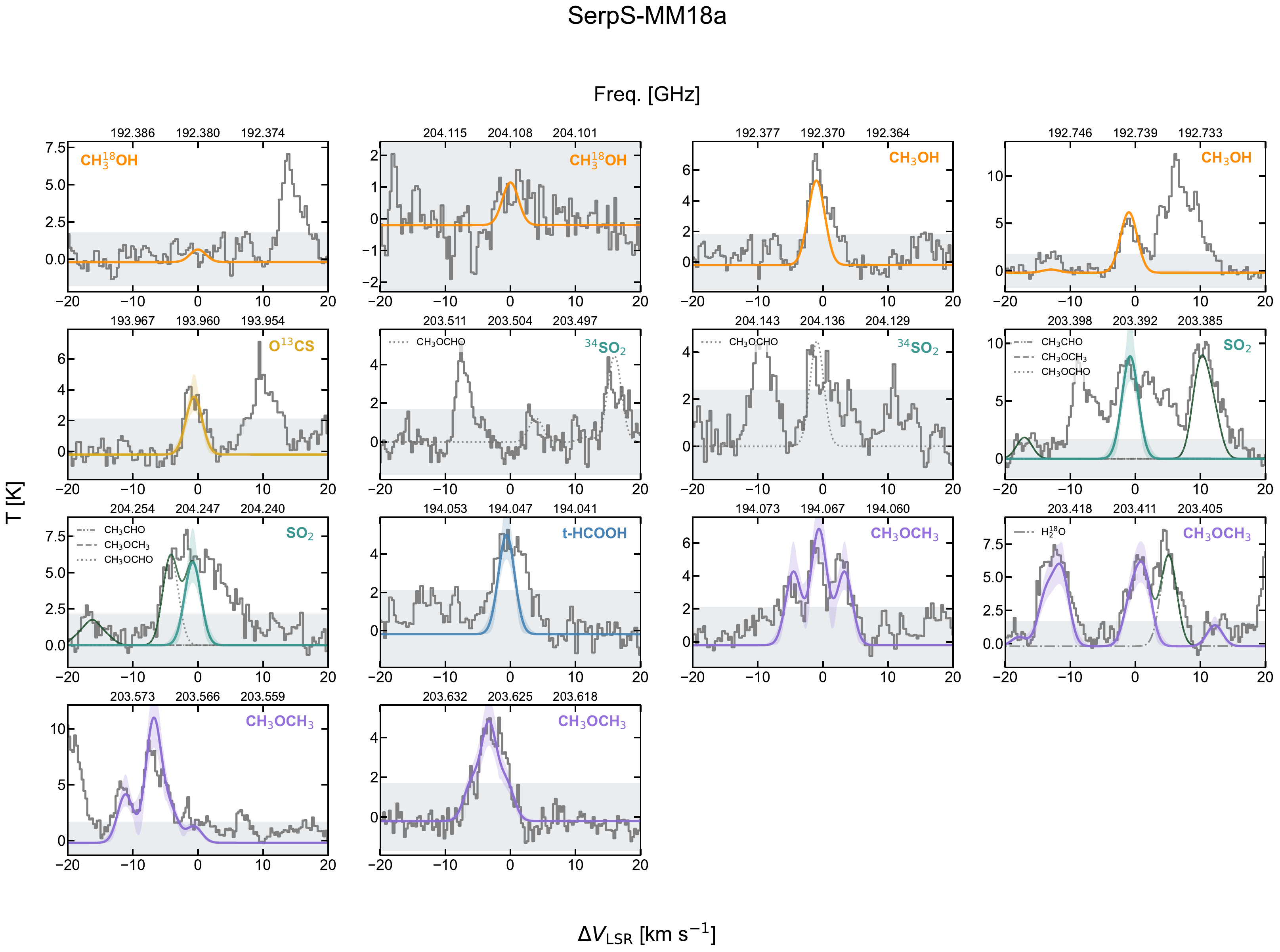}
    \caption{Same as Figure \ref{fig:other_dets_B335}, but for SerpS-MM18a. Potential (unconfirmed) blends with the \ce{t-HCOOH} line at 194.047 GHz include \ce{s-C2H5CHO} and \ce{CH3OCOOH}; with the \ce{SO2} lines at 203.392 and 204.247 GHz include \ce{C2H5OCHO} and gGg'-\ce{(CH2OH)2}. Including their upper limits yields \textit{N}(\ce{t-HCOOH}) and \textit{N}(\ce{SO2}) consistent within their uncertainties.}
    \label{fig:other_dets_SerpSMM18a}
\end{figure*}

\begin{figure*}[htb!]
    \centering
    \includegraphics[width=\linewidth]{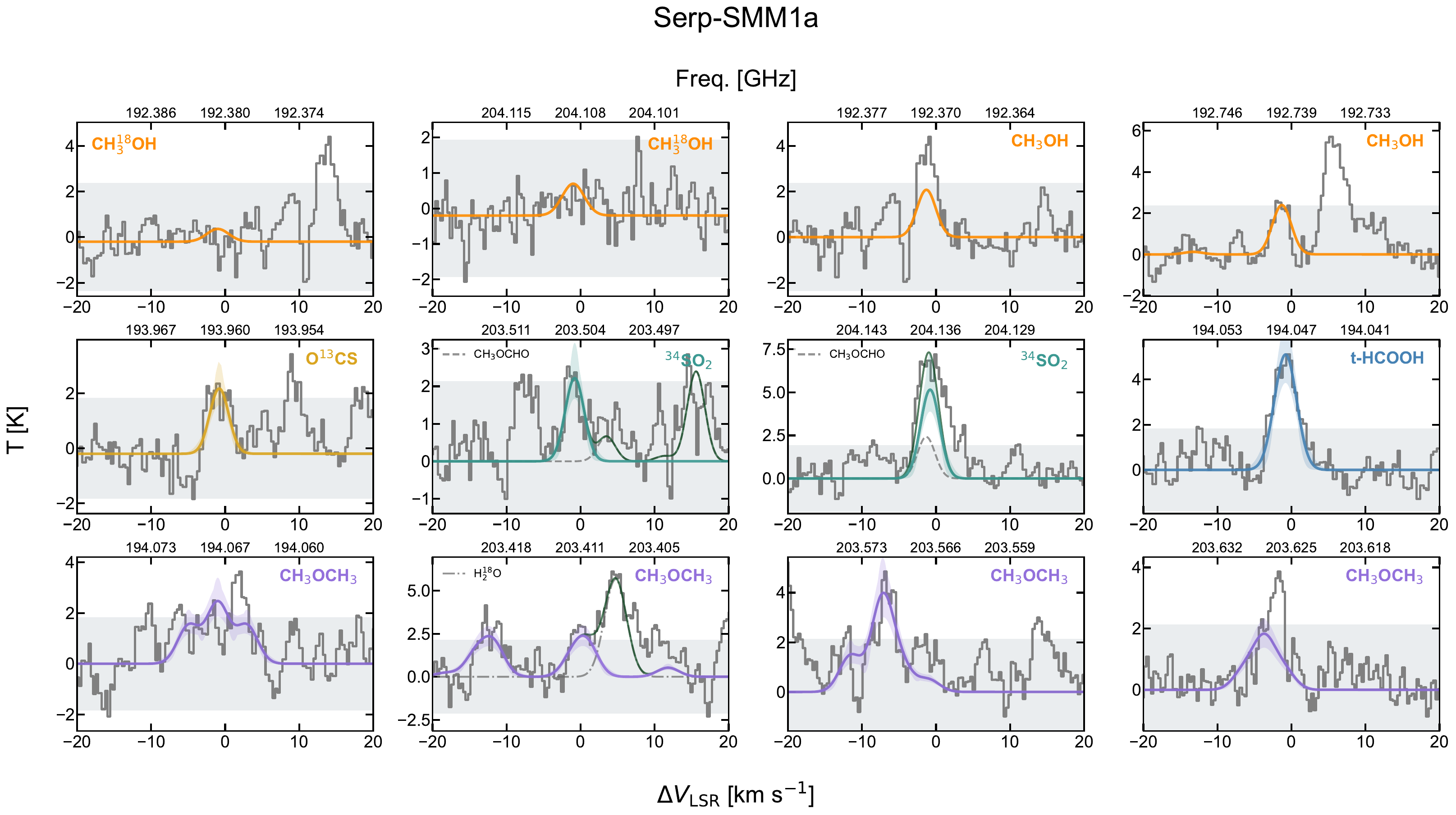}
    \caption{Same as Figure \ref{fig:other_dets_B335}, but for Serp-SMM1a. The underfitting in the \ce{CH3OH} line at 192.370 GHz can be ascribed to small ($\lesssim$25 K) variations in $T_\mathrm{ex}$. The \ce{CH3OCH3} profiles show residual structure that may arise from unidentified blending and self-absorption.}
    \label{fig:other_dets_SerpSMM1a}
\end{figure*}

\begin{figure*}[htb!]
    \centering
    \includegraphics[width=\linewidth]{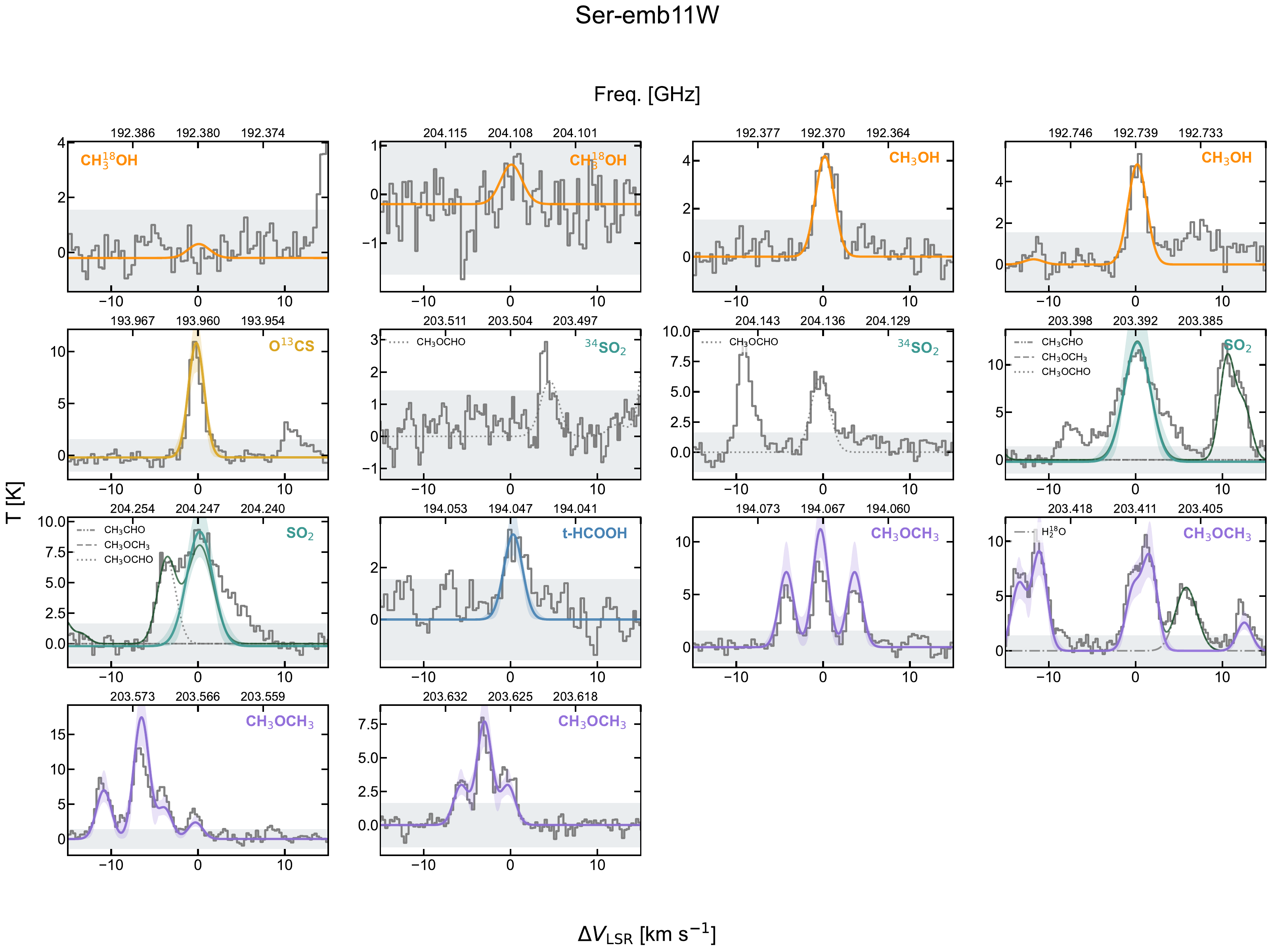}
    \caption{Same as Figure \ref{fig:other_dets_B335}, but for Ser-emb11W. Potential (unconfirmed) blends with the \ce{SO2} lines at 203.392 and 204.247 GHz include \ce{C2H5OCHO} and gGg'-\ce{(CH2OH)2}. Including their upper limits yields \textit{N}(\ce{SO2}) consistent within its uncertainties.}
    \label{fig:other_dets_Ser-emb11W}
\end{figure*}

\begin{figure*}[htb!]
    \centering
    \includegraphics[width=\linewidth]{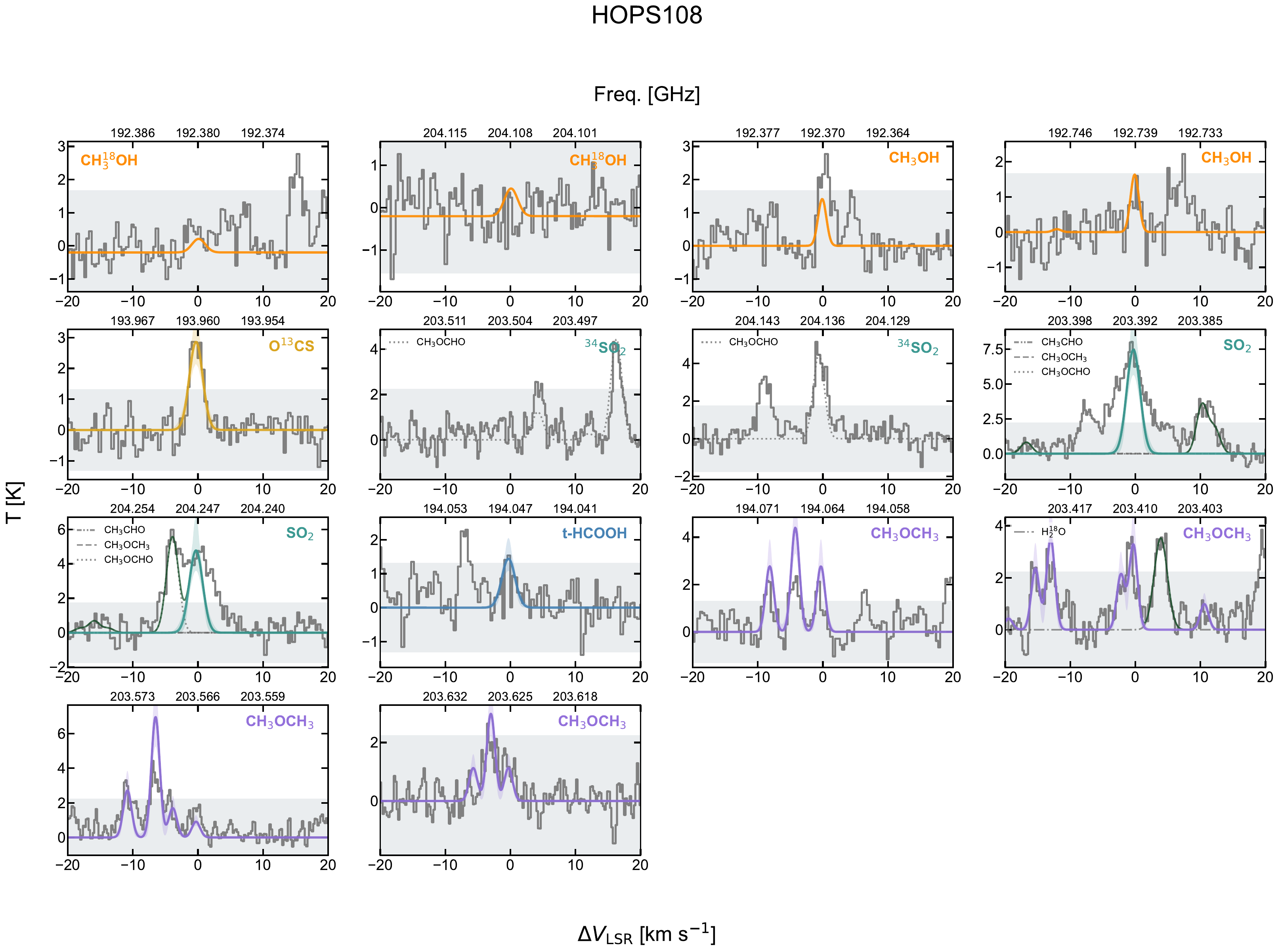}
    \caption{Same as Figure \ref{fig:other_dets_B335}, but for HOPS108. The underfitting in the \ce{CH3OH} line at 192.370 GHz can be ascribed to small ($\lesssim$25 K) variations in $T_\mathrm{ex}$. Potential (unconfirmed) blends with the \ce{SO2} lines at 203.392 and 204.247 GHz include \ce{C2H5OCHO} and gGg'-\ce{(CH2OH)2}. Including their upper limits yields \textit{N}(\ce{SO2}) consistent within its uncertainties. The central torsional \ce{CH3OCH3} sub-components at 194.067, 203.570, and 203.627 GHz may be mildly saturated or self absorbing and were deprioritized in the fit in favor of the optically thinner satellite lines to ensure a more reliable $N$.}
    \label{fig:other_dets_HOPS108}
\end{figure*}

\begin{figure*}[htb!]
    \centering
    \includegraphics[width=\linewidth]{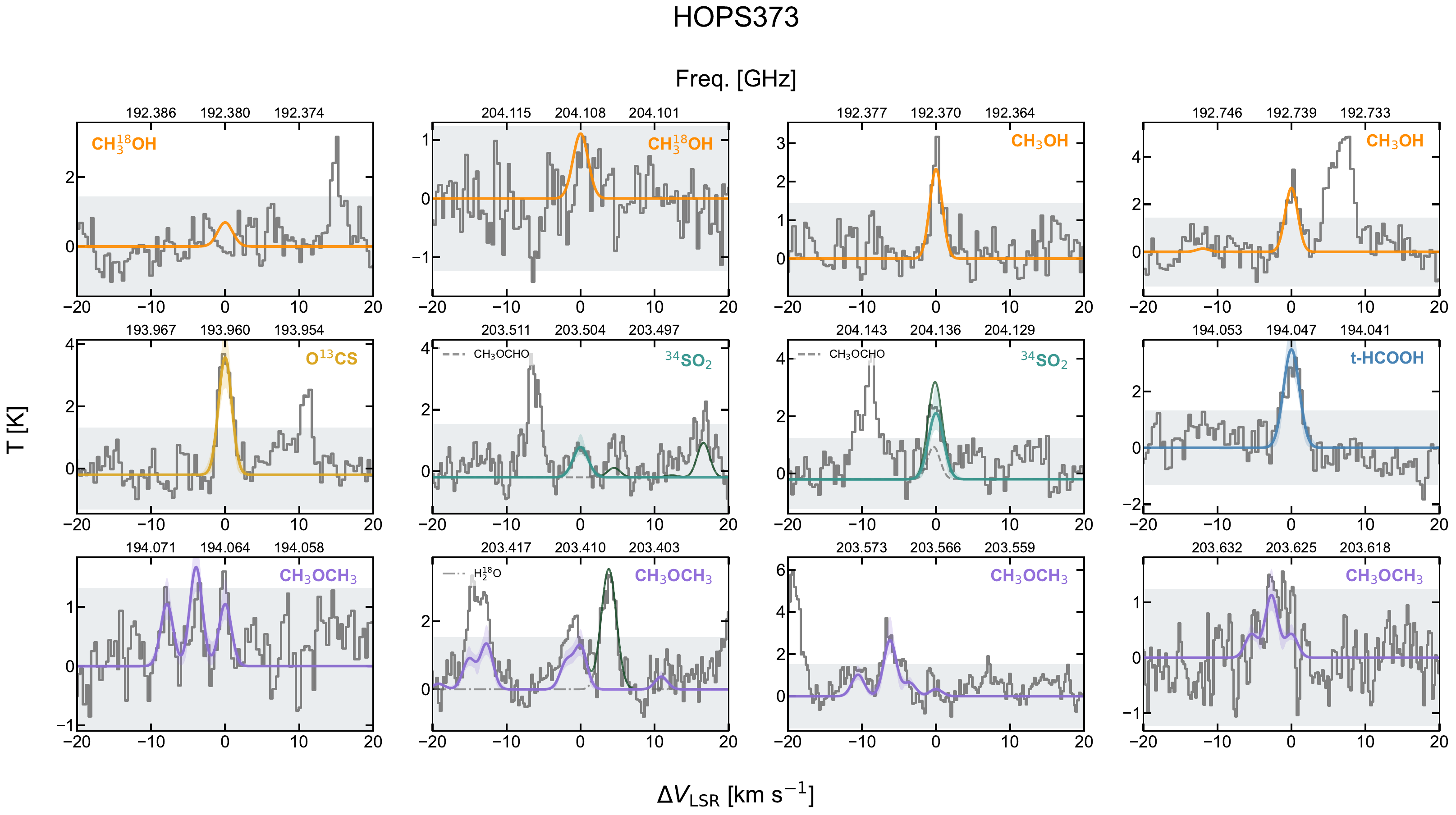}
    \caption{Same as Figure \ref{fig:other_dets_B335}, but for HOPS373. The underfitting in the \ce{CH3OCH3} lines at $\sim$203.4 GHz can be ascribed to small ($\lesssim$25 K) variations in $T_\mathrm{ex}$.}
    \label{fig:other_dets_HOPS373}
\end{figure*}

\begin{figure*}[htb!]
    \centering
    \includegraphics[width=\linewidth]{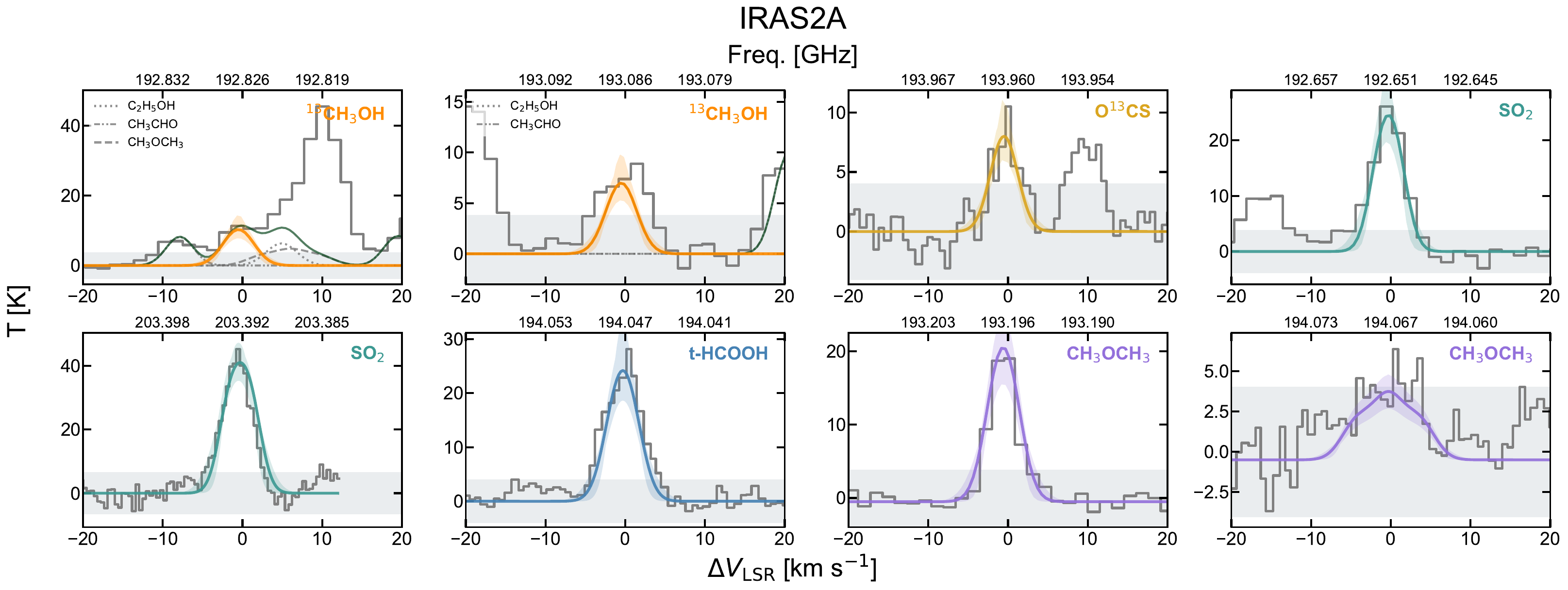}
    \caption{Same as Figure \ref{fig:other_dets_B335}, but for IRAS 2A. Potential (unconfirmed) blends with the \ce{^{13}CH3OH} line at 193.086 GHz include \ce{^{13}CH2CHCN} and \ce{CH3^{13}CH2CN}; including their upper limits yields \textit{N}(\ce{^{13}CH3OH}) consistent within its uncertainty.}
    \label{fig:other_dets_IRAS2A}
\end{figure*}

Overlays of the observational spectra and the best-fit LTE models for the main lines are available in the online journal and, for the peer-review process, are shown in Figures \ref{fig:other_dets_BHR71} -- \ref{fig:other_dets_IRAS2A}. 

\begin{sidewaystable}
\centering
\scriptsize
\setlength{\tabcolsep}{4pt}
\renewcommand{\arraystretch}{1.1}
\caption{Fitting results $^{a}$.}
\begin{tabular}{l| ccc| ccc| ccc| ccc}
\toprule
Source & \multicolumn{3}{c}{H$_2$$^{18}$O (JPL)} & \multicolumn{3}{c}{\ce{^{13}CH3OH} (CDMS)} & \multicolumn{3}{c}{CH$_3$$^{18}$OH (CDMS)} & \multicolumn{3}{c}{\ce{CH3OH} (CDMS)} \\
 & $N$ & FWHM $^{b}$ & $V_{\rm LSR}$ & $N$ & FWHM $^{b}$ & $V_{\rm LSR}$ & $N$ & FWHM $^{b}$ & $V_{\rm LSR}$ & $N$ & FWHM $^{b}$ & $V_{\rm LSR}$ \\
\midrule
B335 $^{c}$ & \(\mathbf{(5.0\pm1.0)\times10^{15}}\) & 5.8 & 7.8 & \(\mathbf{(4.6\pm1.7)\times10^{15}}\) & 4.5 & 7.9 &  &  &  &  &  &  \\
BHR71-IRS1 & \((2.5\pm0.6)\times10^{15}\) & 3.4 & -4.0 & \((4.8\pm1.2)\times10^{15}\) & 3.8 & -4.1 &  &  &  &  &  &  \\
L483 (comp. 1) & \((3.9\pm1.0)\times10^{15}\) & 5.0 & 2.4 &  &  &  &  &  &  &  &  & \\
L483 (comp. 2) & \((2.2\pm0.6)\times10^{15}\) & 5.2 & 9.0 &  &  &  &  &  &  &  &  &  \\
B1-c & \((2.2\pm0.6)\times10^{15}\) & 3.2 & 6.1 & \((1.8\pm0.5)\times10^{16}\) & 3.5 & 6.35 &  &  &  &  &  &  \\
SerpS-MM18a & \((1.4\pm0.4)\times10^{16}\) & 2.9 & 7.5 &  &  &  & \(<2.5\times10^{16}\) & 2.9 & 8.1 & \(>2.7\times10^{18}\) & 3.0 & 7.1 \\
Serp-SMM1a $^{d}$ & \((2.8\pm0.7)\times10^{16}\) & 3.5 & 7.5 &  &  &  & \(<4.3\times10^{16}\) & 3.5 & 7.5 & \(>2.1\times10^{18}\) & 3.0 & 7.2 \\
Ser-emb11W & \((1.1\pm0.3)\times10^{16}\) & 2.9 & 8.6 &  &  &  & \(<1.5\times10^{16}\) & 2.9 & 8.6 & \(>1.7\times10^{18}\) & 2.5 & 8.7 \\
HOPS108 & \((5.5\pm1.4)\times10^{15}\) & 2.4 & 12.4 &  &  &  & \(<1.0\times10^{16}\) & 2.4 & 12.4 & \(\mathbf{>5.0\times10^{17}}\) & 1.5 & 12.2 \\
HOPS373 & \((5.5\pm1.1)\times10^{15}\) & 2.4 & 10.3 &  &  &  & \(<1.7\times10^{16}\) & 2.4 & 10.3 & \(>7.5\times10^{17}\) & 2.0 & 10.3 \\
IRAS16293-2422B & \((2.8\pm0.6)\times10^{16}\) $^{e}$  & 1.3 & 2.6 &  &  &  &  &  &  &  &  &  \\
IRAS2A $^{d}$ & \(\mathbf{(7.0\pm1.8)\times10^{16}}\) & 4.8 & 6.7 & \((1.1\pm0.3)\times10^{17}\) & 4.5 & 7.0 &  &  &  &  &  &  \\
\bottomrule
Source & \multicolumn{3}{c}{\ce{OC^{34}S} (CDMS)} & \multicolumn{3}{c}{\ce{O^{13}CS} (CDMS)} & \multicolumn{3}{c}{\ce{OCS} (CDMS)} & \multicolumn{3}{c}{\ce{^{34}SO2} (CDMS)} \\
 & $N$ & FWHM $^{b}$ & $V_{\rm LSR}$ & $N$ & FWHM $^{b}$ & $V_{\rm LSR}$ & $N$ & FWHM $^{b}$ & $V_{\rm LSR}$ & $N$ & FWHM $^{b}$ & $V_{\rm LSR}$ \\
\midrule
B335 $^{c}$ & \(\mathbf{(5.4\pm1.4)\times10^{14}}\) & 5.8 & 7.9 &  &  &  &  &  &  &  &  &  \\
BHR71-IRS1 & \((5.0\pm1.3)\times10^{14}\) & 3.5 & -4.2 &  &  &  &  &  &  &  &  &  \\
L483 (comp. 1) & \(<2.0\times10^{14}\) & 5.0 & 2.8 &  &  &  &  &  &  &  &  &  \\
L483 (comp. 2) & \(<2.0\times10^{14}\) & 5.0 & 7.7 &  &  &  &  &  &  &  &  &  \\
B1-c &  &  &  &  &  &  & \((2.3\pm0.6)\times10^{15}\) $^{f}$ & 3.2 & 6.0 &  &  &  \\
SerpS-MM18a &  &  &  & \((1.0\pm0.3)\times10^{15}\) & 2.9 & 7.5 &  &  &  &  &  &  \\
Serp-SMM1a $^{d}$ &  &  &  & \((1.4\pm0.3)\times10^{15}\) & 3.0 & 7.7 &  &  &  & \((3.6\pm0.9)\times10^{15}\) & 3.0 & 7.7 \\
Ser-emb11W &  &  &  & \((2.2\pm0.6)\times10^{15}\) & 2.1 & 8.3 &  &  &  &  &  &  \\
HOPS108 &  &  &  & \((6.3\pm1.3)\times10^{14}\) & 2.4 & 12.0 &  &  &  &  &  &  \\
HOPS373 &  &  &  & \((7.3\pm1.9)\times10^{14}\) & 2.1 & 10.3 &  &  &  & \((6.0\pm1.2)\times10^{14}\) & 2.4 & 10.3 \\
IRAS16293-2422B &  &  &  &  &  &  &  &  &  &  &  &  \\
IRAS2A $^{d}$ &  &  &  & \((3.6\pm0.9)\times10^{15}\) & 4.0 & 7.0 &  &  &  &  &  &  \\
\bottomrule
Source & \multicolumn{3}{c}{\ce{SO2} (CDMS)} & \multicolumn{3}{c}{\ce{t-HCOOH} (CDMS)} & \multicolumn{3}{c}{\ce{CH3OCH3} (CDMS)}  & & & \\
 & $N$ & FWHM $^{b}$ & $V_{\rm LSR}$ & $N$ & FWHM $^{b}$ & $V_{\rm LSR}$ & $N$ & FWHM $^{b}$ & $V_{\rm LSR}$  & & & \\
\midrule
B335 $^{c}$ & \(\mathbf{(2.3\pm0.5)\times10^{15}}\) $^{f}$ & 4.8 & 8.0 & \(\mathbf{(1.8\pm0.5)\times10^{15}}\) & 5.3 & 8.2 & \(\mathbf{(4.2\pm1.1)\times10^{15}}\) & 4.8 & 7.9 & & & \\
BHR71-IRS1 & \((9.0\pm2.3)\times10^{14}\) & 3.8 & -4.5 & \((3.2\pm0.8)\times10^{14}\) & 4.0 & -4.8 & \((5.0\pm1.3)\times10^{15}\) & 3.0 & -4.3  & & & \\
L483 (comp. 1) & \((0.6\pm0.1)\times10^{15}\) & 4.2 & 2.8 & \(<1.2\times10^{14}\) & 4.2 & 2.8 & \((4.8\pm1.3)\times10^{15}\) & 4.2 & 2.8  & & & \\
L483 (comp. 2) & \((1.5\pm0.4)\times10^{15}\) & 4.9 & 7.7 & \(<2.7\times10^{14}\) & 4.9 & 7.7 & \((1.3\pm0.3)\times10^{15}\) & 4.9 & 7.7  & & & \\
B1-c & \((3.5\pm0.9)\times10^{14}\) & 3.5 & 6.35 & \((4.1\pm1.1)\times10^{14}\) & 4.1 & 5.7 & \((9.5\pm2.5)\times10^{15}\) & 3.3 & 6.0  & & & \\
SerpS-MM18a & \((2.9\pm0.8)\times10^{15}\) & 2.9 & 7.3 & \((2.8\pm0.7)\times10^{15}\) & 2.9 & 7.5 & \((6.0\pm1.6)\times10^{16}\) & 2.8 & 7.5  & & & \\
Serp-SMM1a $^{d}$ &  &  &  & \((7.0\pm1.8)\times10^{15}\) & 3.5 & 7.7 & \((5.3\pm1.4)\times10^{16}\) & 3.5 & 7.5  & & & \\
Ser-emb11W & \((5.0\pm1.3)\times10^{15}\) & 3.5 & 8.7 & \((1.5\pm0.4)\times10^{15}\) & 2.5 & 8.8 & \(\mathbf{(1.4\pm0.4)\times10^{17}}\) $^{f}$ & 2.0 & 8.2  & & & \\
HOPS108 & \((2.0\pm0.5)\times10^{15}\) & 2.4 & 12.0 & \((6.3\pm1.6)\times10^{14}\) & 2.4 & 12.0 & \((2.0\pm0.5)\times10^{16}\) & 1.5 & 12.0  & & & \\
HOPS373 &  &  &  & \((1.6\pm0.3)\times10^{15}\) & 2.5 & 10.3 & \((1.0\pm0.3)\times10^{16}\) & 2.0 & 10.3  & & & \\
IRAS16293-2422B &  &  &  &  &  &  &  &  &   & & & \\
IRAS2A $^{d}$ & \((2.4\pm0.6)\times10^{16}\) & 4.0 & 7.0 & \((2.6\pm0.7)\times10^{16}\) & 4.5 & 7.2 & \((6.0\pm1.5)\times10^{16}\) & 4.5 & 7.2  & & & \\
\bottomrule
\end{tabular}
    \begin{minipage}{\textwidth}
    \footnotesize
    $^{a}$ Assuming beam-filling emission. $N$ are in units of molecules cm$^{-2}$. FWHM and $V_{\rm LSR}$ are in units of km s$^{-1}$. The databases used in the models are shown in parenthesis.\\
    $^{b}$ 2$\sigma$ uncertainties in FWHM are $\sim30\%$, as derived from the grid fits (see Section \ref{subsec:obs_analy}).\\
    $^{c}$ H$_2^{18}$O and \ce{SO2} from the re-imaged dedicated SPW; other species scaled by 0.54 to the same flux scale (see Section \ref{subsec:mol_dets}).\\
    $^{d}$ LTE fits adopt $T_{\rm bg}=68$ K. (Serp-SMM1a) and $T_{\rm bg}=25$ K (IRAS2A).\\
    $^{e}$ Assuming a source size of 0.5\arcsec.\\
    $^{f}$ Corrected for $\tau$ = 0.44 (\ce{SO2} in B335), 0.96 (\ce{OCS} in B1-c), and 1.51 (\ce{CH3OCH3} in Ser-emb11W); see Appendix \ref{ap:line_tau}.\\
    Main spectroscopic references:\\
    H$_2$$^{18}$O: \cite{deLucia1972}; \ce{^{13}CH3OH}: \cite{Xu1997}; C$_3$$^{18}$OH: \cite{Fisher2007}; \ce{CH3OH}: \cite{Xu2008}; \ce{OC^{34}S}: \cite{Dubrulle1980}; \ce{O^{13}CS}: \cite{Larsen1974}; \ce{OCS}: \cite{Winton1970}; \ce{^{34}SO2}: \cite{Lovas1985}; \ce{SO2} \cite{Muller2005_SO2}; \ce{t-HCOOH}: \cite{Winnewisser2002}; \ce{CH3OCH3}: \cite{Endres2009}.\\
    \end{minipage}
\label{tab:fit_params}
\end{sidewaystable}

\section{Spread factor corner plots}
\label{ap:corner}

\begin{figure*}[htb!]
    \centering
    \includegraphics[width=0.6\linewidth]{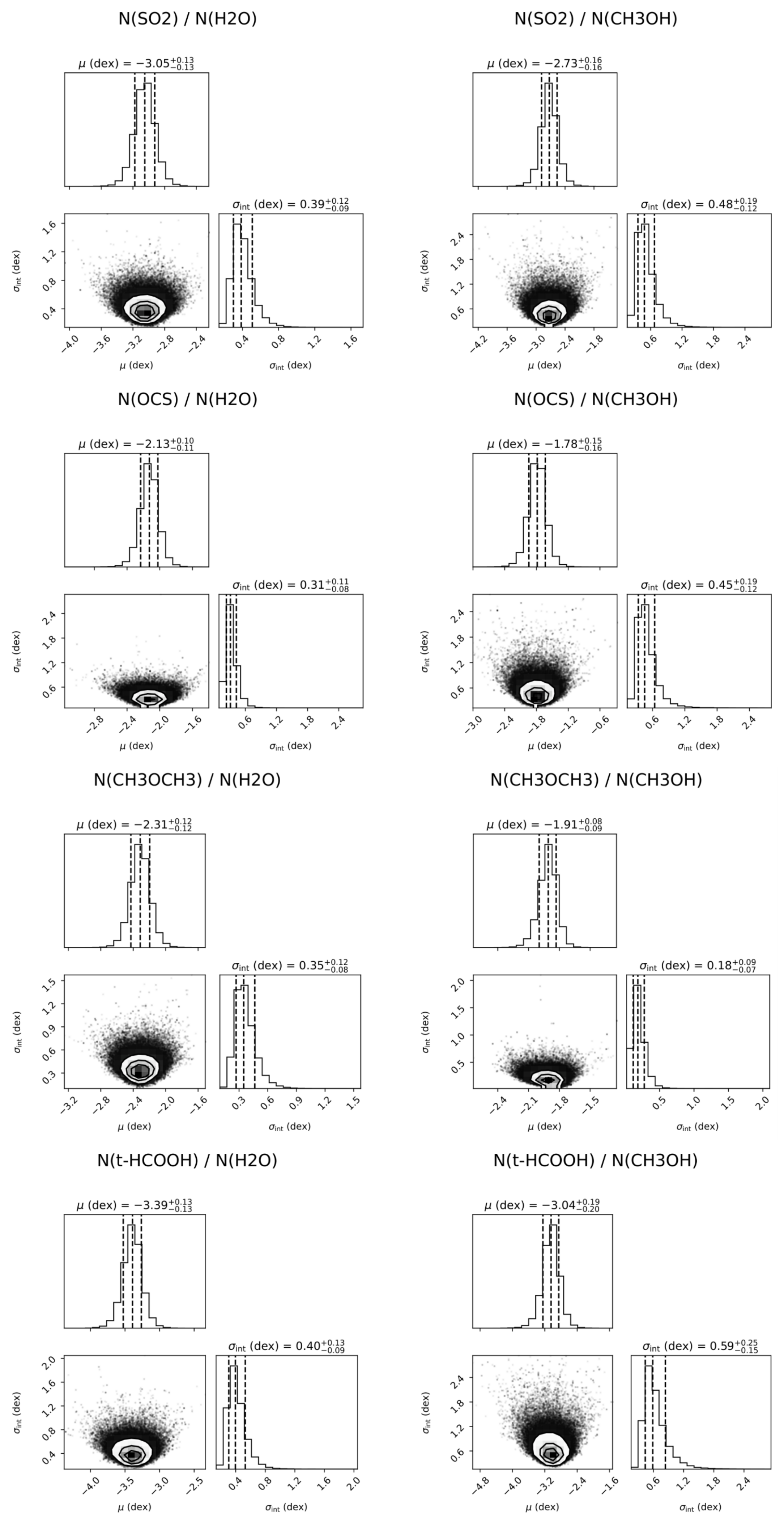}
    \caption{Corner plots showing the posterior distributions of the population mean ($\mu$) and intrinsic scatter ($\sigma_\mathrm{int}$) inferred from the MCMC analysis for the beam-filling ratios. Dashed lines mark the median and $1\sigma$ credible interval.}
    \label{fig:corner_all}
\end{figure*}

Figure \ref{fig:corner_all} shows a mosaic of the posterior corner plots derived from the MCMC analysis of the spread factors for all numerator/denominator combinations.

\bibliography{Biblio}{}
\bibliographystyle{aasjournalv7}



\end{document}